\pdfoutput=1
\RequirePackage{amsthm}
\documentclass[pdflatex,sn-mathphys-num]{sn-jnl}

\usepackage{graphicx}%
\usepackage{multirow}%
\usepackage{amsmath,amssymb,amsfonts}%
\usepackage{amsthm}%
\usepackage{mathtools}%
\usepackage{mathrsfs}%
\usepackage{xcolor}%
\usepackage{textcomp}%
\usepackage{booktabs}%
\usepackage{tabularx}%
\usepackage{algorithm}%
\usepackage{algorithmicx}%
\usepackage{algpseudocode}%
\usepackage[capitalise,noabbrev]{cleveref}%
\let\orcidlogo\undefined%
\usepackage{orcidlink}%

\makeatletter\@ifundefined{theHALG@line}{\newcommand{\theHALG@line}{\thealgorithm.\arabic{ALG@line}}}{\renewcommand{\theHALG@line}{\thealgorithm.\arabic{ALG@line}}}\makeatother
\crefname{assumption}{Assumption}{Assumptions}
\crefname{theorem}{Theorem}{Theorems}
\crefname{lemma}{Lemma}{Lemmas}
\crefname{proposition}{Proposition}{Propositions}
\crefname{corollary}{Corollary}{Corollaries}
\crefname{definition}{Definition}{Definitions}
\crefname{remark}{Remark}{Remarks}
\crefname{algorithm}{Algorithm}{Algorithms}
\crefname{equation}{Equation}{Equations}

\newcommand{\NVunif}{0.711}
\newcommand{\NDzero}{0.708}
\newcommand{\NDfull}{0.553}
\newcommand{\NrelFree}{0.4}
\newcommand{\NrelTail}{22.3}

\newcommand{\NmaxEgapPct}{4\times 10^{-3}}

\newcommand{\NrecOne}{39}

\newcommand{\NminLdummy}{0.414}
\newcommand{\NminLconsec}{0.0075}
\newcommand{\NcoarseFourFirst}{18}
\newcommand{\NcoarseThreeFirst}{41}

\newcommand{\NadFourHundred}{3.0}
\newcommand{\NadEightHundred}{3.8}

\newcommand{\NabortFive}{0.24}

\newcommand{\NrrErrTwoFiftySix}{0.006}
\newcommand{\NchkWF}{3\times 10^{-13}}
\newcommand{\NchkLP}{2\times 10^{-16}}
\newcommand{\NchkRS}{7\times 10^{-16}}

\newcommand{\NprivOneMax}{13}
\newcommand{\NprivOneMin}{5}

\newcommand{\NnPairs}{120}

\newcommand{\NexactGapPairs}{8\times 10^{-4}}
\newcommand{\NexactGapTrip}{5\times 10^{-3}}

\newcommand{\NpairMidRec}{61}
\newcommand{\NtripMidRec}{67}
\newcommand{\NrobUnif}{0.715}
\newcommand{\NrobTail}{0.649}

\newcommand{\NrobWF}{0.958}

\newcommand{\NcompRone}{1.31}
\newcommand{\NcompRfour}{2.53}

\newcommand{\NcapZero}{0.411}

\newcommand{\NfanoZero}{7}

\newcommand{\NchkRob}{1\times 10^{-16}}

\newcommand{\NadSeEight}{0.01}
\newcommand{\NLUnif}{0.594}
\newcommand{\NLFree}{0.508}
\newcommand{\NLFull}{0.553}
\newcommand{\NLCons}{0.530}

\newcommand{\NIofLFree}{0.743}
\newcommand{\NLBestD}{0.502}
\newcommand{\NLBestR}{1.37}
\newcommand{\NLBestK}{3}
\newcommand{\NLBipD}{0.502}
\newcommand{\NLBipR}{0.95}
\newcommand{\NLHidden}{0.488}
\newcommand{\NLHiddenDual}{0.4875}

\newcommand{\NLrelFree}{14.4}
\newcommand{\NLrelFull}{8.8}
\newcommand{\NLrelBest}{1.2}

\newcommand{\NLrelHidden}{4.1}
\newcommand{\NLrelCert}{4.4}
\newcommand{\NLrelCons}{4.3}

\newcommand{\NclsFullMin}{0.3}
\newcommand{\NclsFullMax}{12.5}
\newcommand{\NclsVoIMax}{4.1}
\newcommand{\NclsBestMax}{1.2}
\newcommand{\NclsInfTailMin}{0.5}
\newcommand{\NclsInfTailMax}{26.2}
\newcommand{\NegapXxz}{0.2}
\newcommand{\NegapMaxcut}{5.3}

\newcommand{\NpauliAgree}{25}
\newcommand{\NpairHelpCount}{64}
\newcommand{\NpairHelpMean}{0.26}
\newcommand{\NpairHelpMax}{2.5}
\newcommand{\NpairFullWorse}{118}
\newcommand{\NpairFullMean}{5.3}

\newcommand{\NpairLimGap}{5\times 10^{-4}}
\newcommand{\NpairStepInv}{2000}
\newcommand{\NtripGainMin}{0.1}
\newcommand{\NtripGainMax}{0.9}
\newcommand{\NtripGainUbMax}{1.2}
\newcommand{\NtripLimGap}{0.0020}
\newcommand{\NtripLimVert}{115{,}921}
\newcommand{\NtripFullWorse}{5}
\newcommand{\NprivLimOne}{0.18}

\newcommand{\NestMixFour}{0.580}
\newcommand{\NestEight}{0.580}

\newcommand{\NestTwelve}{0.548}

\newcommand{\NestTwelveFrac}{68}
\newcommand{\NXinfFourLim}{0.594}
\newcommand{\NtrIsingFlip}{16}
\newcommand{\NtrVoIWeakMax}{1.9}
\newcommand{\NtrVoIStrongMax}{8.9}
\newcommand{\NtrMaxcutVoI}{0.40}
\newcommand{\NrzIsInfGain}{0.9}
\newcommand{\NrzRaInfGain}{5.2}
\newcommand{\NrzIsFull}{21.2}
\newcommand{\NrzRaFull}{29.6}

\newcommand{\NrzBestMax}{0.11}

\newcommand{\NLrobFree}{0.587}
\newcommand{\NLrobFull}{0.649}
\newcommand{\NLrobRelFull}{10.4}
\newcommand{\NLsetsCap}{0.958}
\newcommand{\NLsetsFano}{3}
\newcommand{\NLsetsSize}{10}
\newcommand{\NiidTwoIsInfGain}{12.2}
\newcommand{\NiidTwoRaInfGain}{16.0}
\newcommand{\NtrXxzBest}{1.0}
\newcommand{\NtrXxzFull}{5.8}
\newcommand{\NtrIsingBest}{3.7}
\newcommand{\NtrIsingStrongFull}{2.1}
\newcommand{\NnpFullP}{0.081}
\newcommand{\NnpFullN}{0.142}
\newcommand{\NnpFreeP}{0.083}
\newcommand{\NnpFreeN}{0.129}

\theoremstyle{thmstyleone}%
\newtheorem{theorem}{Theorem}%
\newtheorem{lemma}[theorem]{Lemma}%
\newtheorem{proposition}[theorem]{Proposition}%
\newtheorem{corollary}[theorem]{Corollary}%
\theoremstyle{thmstylethree}%
\newtheorem{definition}[theorem]{Definition}%
\newtheorem{assumption}{Assumption}%
\theoremstyle{thmstyletwo}%

\newcommand{\cC}{\mathcal{C}}
\newcommand{\cL}{\mathcal{L}}

\newcommand{\Sstar}{S^\star}
\newcommand{\Chmin}{\mathrm{Ch}_{\min}}
\newcommand{\Ex}{\mathbb{E}}
\newcommand{\dTV}{d_{\mathrm{TV}}}
\newcommand{\simplex}{\Delta_N}
\newcommand{\cA}{\mathcal{A}}
\newcommand{\cX}{\mathcal{X}}
\newcommand{\cK}{\mathcal{K}}
\newcommand{\View}{\mathsf{View}}
\newcommand{\Sim}{\mathsf{Sim}}
\newcommand{\Dfull}{D_{\mathrm{full}}}
\newcommand{\Vrob}{V_{\mathrm{rob}}}
\newcommand{\Dpriv}{D_{\mathrm{priv}}}
\newcommand{\Ch}{\mathrm{Ch}}
\newcommand{\Cinf}{\mathrm{Cost}_{\mathrm{inf}}}
\newcommand{\Clim}{\mathrm{Cost}_{\mathrm{lim}}}
\newcommand{\Chid}{\mathrm{Cost}_{\mathrm{hid}}}
\newcommand{\Dinf}{D_{\mathrm{inf}}}
\newcommand{\Dlim}{D_{\mathrm{lim}}}
\newcommand{\dtr}{d_{\mathrm{tr}}}

\begin{document}

\title[The Leakage Cost of Tailored Traps]{The Leakage Cost of Tailored Traps in Verifiable Blind Quantum Computation}

\author*[1]{\fnm{Noureldin} \sur{Mohamed}\,\orcidlink{0009-0001-4150-8690}}\email{nomo89098@hbku.edu.qa}

\author[1]{\fnm{Saif} \sur{Al-Kuwari}\,\orcidlink{0000-0002-4402-7710}}\email{smalkuwari@hbku.edu.qa}

\affil*[1]{\orgdiv{Qatar Center for Quantum Computing, College of Science and Engineering}, \orgname{Hamad Bin Khalifa University}, \orgaddress{\city{Doha}, \country{Qatar}}}

\abstract{In trap-based verification of blind quantum computation, traps can be placed where an undetected deviation would cause the most damage. Because the damage depends on the client's secret computation, such a tailored placement leaks information and tells the server where to aim. We quantify this leakage cost by comparing an informed server, which knows the computation, with a leak-limited server, which sees only the placement label and chooses the deviation position and its Pauli type as a best response. Under simulation-based blindness, which label-indexed trappified schemes provide, the leak-limited cost depends only on the server's posteriors through a function $G$, and tailoring helps only where $G$ is not convex. We give a computable regret certificate and weak- and strong-detection limits that explain when tailoring helps, and we extend the value-of-information results to realizable trap configurations. In four classes of delegated circuits, water-filling on the class-average profile outperforms full tailoring against a leak-limited server with eight test rounds and detection probability one half, and no announced rule improves on it by more than \NclsVoIMax\%.}


\maketitle

\section{Introduction}
\label{sec:intro}

A client with limited quantum capability can delegate a computation to an untrusted server while hiding the input, the algorithm and the output \cite{childs2005secure,broadbent2009universal,fitzsimons2017private}. In the measurement-based protocol of Broadbent, Fitzsimons and Kashefi \cite{broadbent2009universal}, the server learns only a declared leak, essentially the graph and the measurement order. Verification adds traps, qubits whose outcomes the client can predict, hidden among the positions of the computation \cite{fitzsimons2017unconditionally,kashefi2017optimised,leichtle2021verifying,kapourniotis2022unifying,gheorghiu2019verification}. Blindness makes traps indistinguishable from computation qubits, so a deviating server risks detection.

This paper continues two earlier studies. In Ref.~\cite{mohamed2026where} we treated trap placement as a zero-sum game between a client choosing a trap distribution and a server choosing a Pauli deviation, solved it for every monotone subadditive damage function consistent with a damage profile, and gave the water-filling and damage-weighted placements together with their guarantees. In Ref.~\cite{mohamed2026stopping} we showed that the number of rounds of a variational algorithm leaks the total-variation distance between stopping-time laws, and that a fixed public budget removes this channel. The placements of Ref.~\cite{mohamed2026where} are functions of a damage profile. There the profile is computed from the public graph through flow cones, so the placement contains no secret and may be published \cite[Remark~3]{mohamed2026where}. Finer profiles that use the secret measurement angles concentrate traps better, but a placement computed from them is a function of the secret, and its leakage was not considered. Such a tailored placement moves traps toward the positions that matter for the actual computation, but because the placement rule must be assumed public \cite{kerckhoffs1883cryptographie,shannon1949communication}, it also tells the server which computation is running and therefore where to aim. This paper determines when the first effect outweighs the second.

The answer depends on what the server is assumed to know. A per-computation worst-case cost, as used in Ref.~\cite{mohamed2026where}, credits the server with knowledge of the computation; under this informed model revealing information never hurts the client. Blindness, however, limits the server's information to the leak, which matters for the average damage over the computations a client actually runs. We therefore analyze computation-dependent placement against a leak-limited server, and we treat both the deviation position and its Pauli type as the server's action, since a server that does not know the computation cannot tell which Pauli type is most damaging for it.

The contributions are as follows.
\begin{enumerate}
\item \emph{Two server models with a consistent action space} (\cref{sec:leak}). We show that blindness for label-indexed placements, which trappified schemes in the sense of Ref.~\cite{kapourniotis2022unifying} provide, limits every single-position server to the leak-limited cost plus the blindness error, and that a server reading an announced label attains it (\cref{thm:limited}). The per-position maximum over Pauli types used previously gives a conservative upper bound (\cref{prop:conservative}).
\item \emph{Value of information} (\cref{sec:rd}). Both costs depend on the rule only through the posteriors it induces. The informed cost of a posterior is concave, whereas the leak-limited cost $G$ is not, so the leak-limited optimum is the convex envelope of $G$ at the prior (\cref{thm:value}). A rule leaking $R$ bits changes the cost by at most $\Lambda\sqrt{R\ln2/2}$, and the optimal hidden-label cost, a convex program with a certified dual bound, limits every announced rule (\cref{prop:hiddenlb}).
\item \emph{When tailoring helps} (\cref{sec:when}). A regret certificate gives a computable upper bound on the value of information that vanishes when, on the active water-filling set, the damage of the class-optimal Pauli type is proportional to the class profile (\cref{prop:certificate,cor:proportional}). For independent traps, in the weak-detection limit full tailoring loses a factor $\rho_{\mathrm{weak}}\ge1$, and under strong detection, whenever all profiles share an uncapped active set, its relative cost is a heterogeneity factor, at most one, times a Pauli-ambiguity factor, at least one (\cref{thm:limits}).
\item \emph{Realizable configurations} (\cref{sec:setting}). All structural results hold for any detection model whose passing probabilities are convex in the placement, which includes distributions over independent sets or coloring classes of the graph and correlated detection; the minimax placement remains computable by a generalized water-filling (\cref{lem:gwf}).
\item \emph{Consequences} (\cref{sec:privacy,sec:repeated}). We give the exact informed optimum under worst-case label privacy, show that randomized labels must be cached, identify the leakage that trap placement adds within the fixed budget of Ref.~\cite{mohamed2026stopping}, and bound how fast a probing server learns a hidden label.
\end{enumerate}

All numerical experiments in this paper are new. We evaluate four classes of delegated circuits that share one public circuit shape: variational eigensolvers for random-field Ising and XXZ chains and for weighted MaxCut, and circuits with random angles. Against an informed server, full tailoring reduces the undetected damage by up to \NclsInfTailMax\%. Against a leak-limited server with $T=8$ and $c=\frac12$, water-filling on the class-average profile is better than full tailoring in every class, by \NclsFullMin\% to \NclsFullMax\%, and the certified bound limits every announced rule to an improvement of at most \NclsVoIMax\%. The value of information grows with detection strength, consistent with the weak- and strong-detection endpoints of the limit theorem, and for the Ising class full tailoring overtakes the class-average placement only at $Tc\ge\NtrIsingFlip$. With realizable configurations on the position grid and $T=2$, the informed gain of full tailoring shrinks from \NiidTwoIsInfGain\% to \NrzIsInfGain\% (Ising) and from \NiidTwoRaInfGain\% to \NrzRaInfGain\% (random angles). \Cref{tab:summary} lists the formal results; \cref{tab:experiments} separates the new experiments from those of Refs.~\cite{mohamed2026where,mohamed2026stopping}.

The paper is organized as follows. \Cref{sec:related} reviews related work, and \cref{sec:setting} the protocols and the trap placement model of Ref.~\cite{mohamed2026where} with the extensions used here. \Cref{sec:leak} relates blindness to the two server models, \cref{sec:rd} analyzes the value of information, and \cref{sec:when} gives conditions for when tailoring helps. \Cref{sec:privacy} treats label privacy and \cref{sec:repeated} deviations on several positions, repeated and iterative delegation, and hidden labels. \Cref{sec:numerics} presents the evaluation, \cref{sec:discussion} discusses limitations, and \cref{sec:conclusion} concludes.

\begin{table}[!htbp]
\centering
\caption{Summary of the formal results. ``Leak-limited'' refers to $\Clim$ and ``informed'' to $\Cinf$ (\cref{def:costs}). Results without a citation are new.}
\label{tab:summary}
\small
\begin{tabularx}{\textwidth}{@{}p{2.6cm} X p{3.3cm}@{}}
\toprule
Result & Statement & Assumptions \\
\midrule
\cref{lem:waterfill,lem:gwf} & Minimax placement for $T$ test rounds (Ref.~\cite[Prop.~6]{mohamed2026where}, restated) and for realizable configurations (new) & \cref{ass:detect} \\
\cref{lem:ruleblind,thm:leak} & Label rules are $\kappa$-blind relative to $(\lambda_0,L)$; advantage within $2\kappa$ of $\dTV(Q_C,Q_{C'})$; $I(C;\View)\le I(C;L)$ & \cref{ass:fixed}; part 3 needs $\kappa=0$ \\
\cref{prop:anyserver,thm:limited,prop:conservative} & Informed bound for every server; blind single-position servers cause at most $\Clim+\kappa$, attained with an announced label; per-position maximum is conservative & \cref{ass:detect}, \cref{def:blind} \\
\cref{prop:posterior,prop:shape,thm:value} & Costs depend on posteriors; $g$ concave, $G\le g$, $G$ is $\Lambda$-Lipschitz; optimum $\breve G(\pi)$; change at most $\Lambda\sqrt{R\ln2/2}$ & convex detection model \\
\cref{prop:hidden,prop:hiddenlb} & Hidden-label cost is a convex program whose optimum bounds every announced rule from below & \cref{def:blind} with hidden label \\
\cref{prop:DR,thm:pinsker,prop:grid} & Informed optimum is a convex distortion-rate function, gain $O(\sqrt R)$; certified grid bounds & convex detection model \\
\cref{prop:certificate,lem:powermean,thm:limits} & Regret certificate, zero for proportional profiles; power-mean bound; weak- and strong-detection limits & independent-trap model for \cref{lem:powermean,thm:limits} \\
\cref{lem:tv,prop:Peps,thm:privexact,cor:simple,prop:privlim} & Privacy as posterior constraints; exact informed optimum by a linear program over $2^{|\cC|}-2$ vertices; leak-limited change at most $\Lambda\tanh(\varepsilon/4)$ & $\varepsilon$-label privacy \\
\cref{prop:robust,prop:compose,thm:session} & Robust bound of Ref.~\cite{mohamed2026where} in both models; fresh labels accumulate leakage; within a fixed budget, session labels leak at most $I(C;L)$ and per-iteration tailoring reveals $\tau$ & Pauli-resolved subadditivity; \cref{ass:fresh} \\
\cref{thm:probe,prop:fano} & Identification error $\le(K-1)e^{-\lfloor m/|\Sstar|\rfloor\Chmin}$; any strategy needs $m\ge((1-\delta)\log_2K-1)/\mathrm{Cap}$ & public rule, hidden label, client continues after aborts \\
\bottomrule
\end{tabularx}
\end{table}

\section{Related work}
\label{sec:related}

Blind quantum computation goes back to Childs \cite{childs2005secure}, who gave a protocol for secure assisted computation; universal blind quantum computation in the measurement-based model was introduced in Ref.~\cite{broadbent2009universal} and made verifiable with traps in Refs.~\cite{fitzsimons2017unconditionally,kashefi2017optimised}, with an interactive-proof formulation in Ref.~\cite{aharonov2010interactive}. Leichtle \emph{et al.}~\cite{leichtle2021verifying} interleave computation and test rounds for noise robustness, and Kapourniotis \emph{et al.}~\cite{kapourniotis2022unifying} formalize trappified schemes in the abstract cryptography framework \cite{maurer2011abstract,dunjko2014composable}. Blind computation has been demonstrated with photons \cite{barz2012demonstration}, and verifiable blind computation with photons \cite{barz2013experimental} and trapped ions \cite{drmota2024verifiable}; reviews are given in Refs.~\cite{fitzsimons2017private,gheorghiu2019verification}.

Our earlier work \cite{mohamed2026where} introduced the placement game, the damage class and the robust bound on which this paper builds, and analyzed brickwork patterns, damage-weighted placement and general servers; it did not consider what a computation-dependent placement reveals. Ref.~\cite{mohamed2026stopping} analyzed the leakage of the stopping time of variational algorithms; here we restrict attention to the additional leakage caused by trap placement. Trap placement is a security game \cite{tambe2011security}: Stackelberg and Nash strategies coincide under mild conditions \cite{korzhyk2011stackelberg}, and optimal coverage against known target values can be computed by equalizing the attacker's payoffs over a growing set of targets \cite{kiekintveld2009computing}. Here the target values are private and partly revealed by the defender's own strategy, which makes the game one of incomplete information \cite{aumann1995repeated} and the client's problem one of information design \cite{kamenica2011bayesian}. Our worst-case privacy notion is local differential privacy with every pair of computations as neighbors, whose extremal mechanisms were characterized by Kairouz, Oh and Viswanath \cite{kairouz2016extremal}. The informed problem is a one-shot distortion-rate problem \cite{shannon1959coding,cover2006elements,blahut1972computation,arimoto1972algorithm,csiszar1984information}, and probing a hidden label is hypothesis testing with controlled observations \cite{chernoff1959sequential,chernoff1952measure}.

\section{Protocols and trap placement model}
\label{sec:setting}

\subsection{Blind delegation, traps and trappified schemes}
\label{sec:traps}

In the protocol of Ref.~\cite{broadbent2009universal} the client sends qubits $\lvert+_{\theta_v}\rangle$ with secret $\theta_v\in\{k\pi/4\}$, the server entangles them according to a public graph $\Gamma$, and the client announces measurement angles $\delta_v=\phi'_v+\theta_v+r_v\pi$ that are uniformly distributed and independent of the computation angles $\phi_v$ \cite{raussendorf2001oneway,danos2006determinism}. Traps are qubits whose outcome the client can predict; in the construction of Ref.~\cite{fitzsimons2017unconditionally} a trap's neighbors are dummy qubits in $\lvert0\rangle$ or $\lvert1\rangle$, so the traps of one round form an independent set of $\Gamma$. Leichtle \emph{et al.}~\cite{leichtle2021verifying} interleave computation rounds with indistinguishable test rounds, each placing traps on a color class of a coloring of $\Gamma$, and accept if few test rounds fail. The client's randomness twirls a deviation into a mixture of Pauli errors on its support \cite{gheorghiu2019verification}. A trappified scheme \cite{kapourniotis2022unifying} is an efficiently sampleable distribution over trappified canvases that share the graph, the outputs and the order; its composable security theorem \cite[Thm.~8]{kapourniotis2022unifying} has the scheme itself in the leak (theorem and definition numbers of Ref.~\cite{kapourniotis2022unifying} refer to arXiv:2206.00631v4), and the protocol hides which canvas was used.

\subsection{Placement model of Ref.~\texorpdfstring{\cite{mohamed2026where}}{[P1]} and the extensions used here}
\label{sec:model}

\begin{table}[!htbp]
\centering
\caption{Notation.}
\label{tab:notation}
\small
\begin{tabularx}{\columnwidth}{@{}l X@{}}
\toprule
$[N]$, $\cA$ & positions; actions $a=(i,P)$, $P\in\{X,Y,Z\}$ \\
$T,\ c$ & test rounds; detection probability \\
$x\in\cX$ & placement ($p\in\simplex$ or $\sigma\in\Delta(\cK)$) \\
$\alpha_S(x)$ & probability that a deviation on $S$ passes \\
$w_{C,a}$, $w_C$ & damage of action $a$; profile $w_{C,i}=\max_Pw_{C,i,P}$ \\
$V,\ V^\star$ & undetected damage of a placement; its minimum \\
$\cC,\ \pi$ & class of computations, prior \\
$Q(\ell\mid C),\ x_\ell$ & label channel, placement of label $\ell$ \\
$q_\ell,\ \mu_\ell$ & label probability, posterior on $\cC$ \\
$u_\mu$ & server-side profile $u_{\mu,i}=\max_P\sum_C\mu(C)w_{C,i,P}$ \\
$\Cinf,\ \Clim$ & informed and leak-limited cost of a rule \\
$g,\ G$ & informed and leak-limited cost of a posterior \\
$\Lambda$ & spread $\max_a(\max_Cw_{C,a}-\min_Cw_{C,a})$ \\
$R=I(C;L)$ & leakage of a rule, bits per execution \\
$\kappa$ & blindness error \\
\bottomrule
\end{tabularx}
\end{table}

We use the model of Ref.~\cite{mohamed2026where}, with the extensions marked below; \cref{tab:notation} collects the notation. Positions $[N]$ are the places where the server can deviate, and after twirling a deviation is a Pauli operator with support $S\subseteq[N]$.

\begin{assumption}[Detection and persistence {\cite[Hyps.~2, 3, 5]{mohamed2026where}}]
\label{ass:detect}
A trap inside the support of a deviation flags with probability $c\in(0,1]$, independently of other traps and of the Pauli type, and a trap outside the support does not flag. Given the placement in use, trap positions are independent of the server's view, and rounds are indistinguishable to the server. The server is \emph{persistent}: it applies the same deviation in every round of an execution. (Ref.~\cite{mohamed2026where} requires a flag probability of at least $c$; we take equality, the worst case for the client.)
\end{assumption}

In the base template of Ref.~\cite{mohamed2026where}, each of $T$ test rounds places one trap drawn from a placement $p\in\simplex$, so a persistent deviation on $S$ passes with probability $\alpha_S(p)=(1-c\,p(S))^T$ \cite[Lemma~1]{mohamed2026where}. A \emph{damage function} assigns each support a damage in $[0,1]$; the \emph{damage profile} is its value on single positions, and the class of monotone subadditive damage functions consistent with a profile $w$ has largest member $\min\{1,w(S)\}$ \cite[Lemma~2]{mohamed2026where}.

\emph{Extension 1: Pauli-resolved damage.} We record the damage $w_{C,(i,P)}$ of each single-position action $a=(i,P)$ for computation $C$, and write $w_{C,i}=\max_Pw_{C,i,P}$ for the profile. In \cref{sec:numerics}, $w_{C,i,P}$ is the total-variation change of the output distribution when $P$ is inserted at $i$; by $\lvert\Ex_PO-\Ex_{P'}O\rvert\le2\lVert O\rVert_\infty\dTV(P,P')$ it bounds the change of every observable diagonal in the measured basis.

\emph{Extension 2: realizable configurations and correlated detection.} A \emph{detection model} is a convex set $\cX$ of placements and, for every support $S$, a passing probability $\alpha_S:\cX\to[0,1]$ that is convex. In the independent-trap model $\cX=\simplex$ with $\alpha_S(p)=(1-cp(S))^T$. In a \emph{realizable} model each test round places traps on a configuration $K$ drawn from $\sigma\in\Delta(\cK)$, where $\cK$ is a family of independent sets of the position graph, such as the color classes of one or several colorings, and a deviation on $S$ passes a round with probability $f(\lvert S\cap K\rvert)$ for a non-increasing $f$ with $f(0)=1$; then $\alpha_S(\sigma)=(\sum_K\sigma(K)f(\lvert S\cap K\rvert))^T$ is convex in $\sigma$ as a power of a non-negative linear function. Independent flagging is $f(k)=(1-c)^k$; fully correlated flagging is $f(k)=1-c\,\mathbb 1[k\ge1]$. Distributions over independent sets, including damage-weighted ones and fully correlated set detection, were treated in Ref.~\cite[Sec.~VIII, Lemma~4]{mohamed2026where}; what is new here is their use inside the leakage analysis. For single positions only the marginals $m_i(\sigma)=\Pr_\sigma[i\in K]$ matter: $\alpha_{\{i\}}=(1-c\,m_i)^T$ with $c=1-f(1)$.

\begin{definition}[Undetected damage]
\label{def:V}
For a placement $x$ and single-position damage $w$ (a profile), $V(x,w)=\max_iw_i\,\alpha_{\{i\}}(x)$ and $V^\star(w)=\min_{x\in\cX}V(x,w)$.
\end{definition}

$V$ is a figure of merit for comparing placements, not the soundness error of a protocol, which also depends on acceptance thresholds and the number of computation rounds. The minimax placement in the independent-trap model is the water-filling placement of Ref.~\cite[Thm.~1, Prop.~6]{mohamed2026where}, for one and for $T$ rounds; we restate it with the cap at one made explicit. Positions with zero damage need no traps and are dropped; for positive damage let $\varphi_i(v)=\min\{1,c^{-1}(1-\min\{1,v/w_i\}^{1/T})\}$.

\begin{lemma}[Water-filling for $T$ rounds {\cite[Prop.~6]{mohamed2026where}}]
\label{lem:waterfill}
In the independent-trap model, $V^\star(w)=\min\{v\ge\max_iw_i(1-c)^T:\sum_i\varphi_i(v)\le1\}$, and every $p\in\simplex$ with $p\ge\varphi(V^\star(w))$ is optimal.
\end{lemma}

\begin{proof}
The term $w_i(1-cp_i)^T$ is at most $v$ exactly when $p_i\ge\varphi_i(v)$, which is attainable with $p_i\le1$ once $v\ge w_i(1-c)^T$. Hence $V(p,w)\le v$ for some $p\in\simplex$ if and only if $\sum_i\varphi_i(v)\le1$, and $\sum_i\varphi_i$ is continuous and non-increasing.
\end{proof}

\begin{lemma}[Generalized water-filling]
\label{lem:gwf}
In a realizable model let $\mathcal M\subseteq[0,1]^N$ be the convex set of achievable marginals. Then $V^\star(w)=\min\{v\ge\max_iw_i(1-c)^T:\exists m\in\mathcal M,\ m\ge\varphi(v)\}$, and the test is a linear program in $\sigma$. If $\cK$ is closed under taking subsets, $\mathcal M$ is down-closed and the test reduces to $\varphi(v)\in\mathcal M$. If $\cK$ consists of all independent sets of a bipartite position graph with edge set $E$, then $\mathcal M=\{m\in[0,1]^N:m_a+m_b\le1\ \forall(a,b)\in E\}$ \cite[Sec.~II-G]{mohamed2026where}.
\end{lemma}

\begin{proof}
For $v\ge\max_iw_i(1-c)^T$, $V(\sigma,w)\le v$ if and only if $m(\sigma)\ge\varphi(v)$; below that level no placement attains $v$. If $\cK$ is closed under subsets, removing traps from configurations lowers any coordinate of an achievable marginal, so $\mathcal M$ is down-closed. The last claim is the bipartite stable set polytope: the edge-vertex incidence matrix is totally unimodular, so the polytope has integral vertices, which are independent sets.
\end{proof}

Both lemmas reduce the minimax placement to bisection on the water level $v$ with a feasibility test (\cref{alg:waterfill}). The color classes of a fixed coloring are not closed under subsets, so for them the general test is needed.

\begin{algorithm}[!htbp]
\caption{Generalized water-filling}
\label{alg:waterfill}
\small
\begin{algorithmic}[1]
\Require profile $w$, $T$, $c$, achievable marginals $\mathcal M$, tolerance $\delta$
\State $v_{\mathrm{lo}}\gets\max_iw_i(1-c)^T$, \quad $v_{\mathrm{hi}}\gets\max_iw_i$
\While{$v_{\mathrm{hi}}-v_{\mathrm{lo}}>\delta$}
\State $v\gets(v_{\mathrm{lo}}+v_{\mathrm{hi}})/2$
\If{some $m\in\mathcal M$ has $m\ge\varphi(v)$} $v_{\mathrm{hi}}\gets v$ \Else\ $v_{\mathrm{lo}}\gets v$ \EndIf
\EndWhile
\State \Return $v_{\mathrm{hi}}$ and a placement with marginals at least $\varphi(v_{\mathrm{hi}})$
\end{algorithmic}
\end{algorithm}

\begin{definition}[Placement rule]
\label{def:rule}
Let $\cC$ be a finite class of computations with prior $\pi$ and common public data $\lambda_0$; the class, the prior and the damage of its members are known to both parties, and only which member runs is secret. A placement rule is a pair $(Q,\{x_\ell\}_{\ell\in\cL})$: the client draws a label $L\sim Q_C=Q(\cdot\mid C)$ and uses placement $x_L$. The rule is public, and its leakage is $R=I(C;L)$. We write $q_\ell=\sum_C\pi(C)Q(\ell\mid C)$ and $\mu_\ell(C)=\pi(C)Q(\ell\mid C)/q_\ell$.
\end{definition}

In the sense of \cref{def:rule}, a rule with one label is \emph{leak-free}; \emph{full tailoring} is $L=C$ with $x_C$ minimizing $V(\cdot,w_C)$.

\subsection{Information-theoretic tools}
\label{sec:info}

Entropy and mutual information are in bits, the Kullback--Leibler divergence $D_{\mathrm{KL}}$ in nats, and $\dTV(P,Q)=\frac12\sum_x\lvert P(x)-Q(x)\rvert$ is the best advantage in distinguishing $P$ from $Q$ with one sample; for quantum states we use the trace distance $\dtr$, which obeys $\lvert\mathrm{Tr}[O(\rho-\sigma)]\rvert\le\dtr(\rho,\sigma)$ for $0\le O\le I$. We use data processing, Pinsker's inequality $\dTV\le\sqrt{D_{\mathrm{KL}}/2}$, Fano's inequality and Chernoff's theorem \cite{cover2006elements,chernoff1952measure}. For a function $f$ on the simplex of distributions on $\cC$, its lower convex envelope $\breve f$ is the largest convex function below $f$; $\breve f(\pi)=\min\{\sum_kq_kf(\mu_k):\sum_kq_k\mu_k=\pi\}$ over at most $|\cC|$ points \cite{rockafellar1970convex}. In information design \cite{kamenica2011bayesian}, every family of posteriors averaging to the prior arises from some signal, so a sender whose loss depends on the receiver's posterior attains $\breve f(\pi)$ at best.

\section{Blindness and the two server models}
\label{sec:leak}

For a computation $C$ and a fixed server strategy, let $\rho^C_{L\View}=\sum_\ell Q(\ell\mid C)\lvert\ell\rangle\langle\ell\rvert\otimes\rho^{C,\ell}_{\View}$ be the joint state of the client's label and the server's view, where $\rho^{C,\ell}_{\View}$ is the view when the client uses label $\ell$.

\begin{assumption}[Blindness for each fixed placement]
\label{ass:fixed}
For every label $\ell$, the protocol run with placement $x_\ell$ is $\kappa$-blind with leak $(\lambda_0,\ell)$: for every server strategy there is a channel $\Sim$ with $\dtr(\rho^{C,\ell}_{\View},\Sim(\lambda_0,\ell))\le\kappa$ for all $C$ and $\ell$.
\end{assumption}

\Cref{ass:fixed} is established, not merely assumed, whenever each $x_\ell$ is a trappified scheme in the sense of Ref.~\cite[Defs.~9--10]{kapourniotis2022unifying}: the composable security theorem \cite[Thm.~8]{kapourniotis2022unifying} constructs an ideal resource whose leak is the computation class, the graph, the scheme and the order, so the label is the only computation-dependent part, and the blindness of this construction rests on the perfect blindness of the underlying protocol \cite[Thm.~7]{kapourniotis2022unifying}. Distributions over trap configurations that are independent sets of the graph, such as the color classes of the test rounds of Ref.~\cite{leichtle2021verifying}, which contain no computation, are realizable placements of this type. The independent-trap model is the realizable model whose configurations are single positions, the base template of Ref.~\cite{mohamed2026where}, so it is covered as well whenever its single-trap canvases satisfy the conditions of Ref.~\cite[Defs.~9--10]{kapourniotis2022unifying}.

\begin{definition}[Blindness relative to a label]
\label{def:blind}
A rule is $\kappa$-blind relative to $(\lambda_0,L)$ if for every server strategy there is a channel $\Sim$ such that, for every $C$,
\begin{multline}
\dtr\Big(\rho^C_{L\View},\\
\sum_\ell Q(\ell\mid C)\lvert\ell\rangle\langle\ell\rvert\otimes\Sim(\lambda_0,\ell)\Big)\le\kappa.
\label{eq:blind}
\end{multline}
The label is \emph{announced} if the states $\Sim(\lambda_0,\ell)$ have orthogonal supports, and \emph{hidden} if $\Sim(\lambda_0,\ell)$ does not depend on $\ell$.
\end{definition}

\begin{lemma}[Label rules are blind]
\label{lem:ruleblind}
Under \cref{ass:fixed}, every rule satisfies \cref{eq:blind}.
\end{lemma}

\begin{proof}
Both states are block diagonal in the label with weights $Q(\ell\mid C)$, so their distance is $\sum_\ell Q(\ell\mid C)\dtr(\rho^{C,\ell}_\View,\Sim(\lambda_0,\ell))\le\kappa$.
\end{proof}

\begin{theorem}[Information revealed by the placement]
\label{thm:leak}
Let a rule satisfy \cref{eq:blind}. (1) $\dtr(\rho^C_\View,\rho^{C'}_\View)\le\dTV(Q_C,Q_{C'})+2\kappa$. (2) If the label is announced, $\dtr(\rho^C_\View,\rho^{C'}_\View)\ge\dTV(Q_C,Q_{C'})-2\kappa$. (3) If $\kappa=0$, $I(C;\View)\le I(C;L)$, with equality for an announced label.
\end{theorem}

\begin{proof}
(1) Tracing out the label and applying data processing to the channel $\ell\mapsto\Sim(\lambda_0,\ell)$ bounds the distance of the simulated views by $\dTV(Q_C,Q_{C'})$; the triangle inequality adds $2\kappa$. (2) Measuring the support projectors recovers $\ell$ from a simulated view. (3) With $\kappa=0$, $C\to L\to\View$ is a Markov chain; if the label is announced, $L$ is a function of the view.
\end{proof}

Under full tailoring with an announced label, two computations with different labels are therefore distinguished with advantage at least $1-2\kappa$. What the server learns determines how well it can aim. The \emph{informed} server knows $C$, for example from side information; the \emph{leak-limited} server knows only what blindness allows, and chooses an action $a=(i,P)$.

\begin{proposition}[Informed bound]
\label{prop:anyserver}
Under \cref{ass:detect}, a persistent server choosing its action as any randomized function of its view and side information causes expected undetected damage at most $V(x,w_C)$ of \cref{def:V} when the client uses placement $x$ for computation $C$.
\end{proposition}

\begin{proof}
Trap positions are independent of the action given the placement, and action $(i,P)$ passes with probability $\alpha_{\{i\}}(x)$ and causes damage $w_{C,i,P}\le w_{C,i}$; average over the action.
\end{proof}

\begin{definition}[Costs of a rule]
\label{def:costs}
For a rule $(Q,x)$ the informed and the leak-limited costs are
\begin{align}
\Cinf(Q,x)&=\sum_C\pi(C)\sum_\ell Q(\ell\mid C)\,V(x_\ell,w_C),\label{eq:cinf}\\
\Clim(Q,x)&=\sum_\ell\max_{(i,P)\in\cA}\sum_C\pi(C)Q(\ell\mid C)\notag\\
&\qquad\times w_{C,i,P}\,\alpha_{\{i\}}(x_\ell).\label{eq:clim}
\end{align}
\end{definition}

In $\Clim$, a server that knows the label and the rule forms the posterior $\mu_\ell$ and selects the position and the Pauli type with the largest posterior-averaged undetected damage. It does not know which Pauli type is most damaging for the actual computation, so the maximum over $P$ is taken after the average over $C$.

\begin{theorem}[Undetected damage against a blind server]
\label{thm:limited}
Let a rule satisfy \cref{eq:blind} and let \cref{ass:detect} hold. For every persistent server strategy that applies a single-position action chosen by a measurement on its view, the prior-averaged expected undetected damage is at most $\Clim(Q,x)+\kappa$. If the label is announced, a server that knows the rule attains at least $\Clim(Q,x)-\kappa$.
\end{theorem}

\begin{proof}
Let $\{E_a\}$ be the measurement selecting the action. Given $L=\ell$ and action $a=(i,P)$ the deviation passes with probability $\alpha_{\{i\}}(x_\ell)$, independently of the view, so the expected undetected damage for $C$ is $\mathrm{Tr}[O_C\rho^C_{L\View}]$ with $O_C=\sum_{\ell,a}w_{C,a}\alpha_{\{i\}}(x_\ell)\lvert\ell\rangle\langle\ell\rvert\otimes E_a$ and $0\le O_C\le I$. Replacing the state by the simulated one changes the value by at most $\kappa$. In the simulated state, $P(a\mid\ell)=\mathrm{Tr}[E_a\Sim(\lambda_0,\ell)]$ does not depend on $C$, so the prior average is $\sum_\ell\sum_aP(a\mid\ell)\sum_C\pi(C)Q(\ell\mid C)w_{C,a}\alpha_{\{i\}}(x_\ell)\le\Clim(Q,x)$. With an announced label, the server reads $\ell$ and applies the maximizing action, which attains $\Clim$ in the simulated state.
\end{proof}

$\Cinf$ is a guarantee for every computation, whatever the server knows; for a fixed computation, the attack ``always apply action $a$'' needs no information, so $\Cinf$ is also the per-computation worst case against a blind server. $\Clim$ is an average-case figure of merit over $C\sim\pi$ against a server whose prior is $\pi$; it does not cover a server with a sharper prior. Charging the leak-limited server with the per-position maximum $w_{C,i}$ would credit it with knowledge of the best Pauli type for the actual computation.

\begin{proposition}[Conservative bound]
\label{prop:conservative}
Let $\Clim^{\mathrm{cons}}$ be \cref{eq:clim} with $w_{C,i,P}$ replaced by $w_{C,i}$. Then $\Clim\le\Clim^{\mathrm{cons}}\le\Cinf$, with $\Clim=\Clim^{\mathrm{cons}}$ when, at every position, one Pauli type maximizes the damage of every computation.
\end{proposition}

\begin{proof}
$\max_P\sum_C\mu(C)w_{C,i,P}\le\sum_C\mu(C)\max_Pw_{C,i,P}$, with equality when the maximizing $P$ is common; the second inequality exchanges a sum over labels of maxima with a sum of maxima over computations.
\end{proof}

\Cref{ass:detect} uses one flag probability for all Pauli types. In practice it can depend on the type: for traps prepared in the $XY$ plane, a $Z$ error always flips the trap outcome, whereas $X$ and $Y$ errors flip it only for some trap angles. Taking $c$ as the smallest flag probability makes $\Cinf$ and $\Clim$ upper bounds on the true costs. With flag probabilities $c_P\ge c$, the exact costs follow by replacing $\alpha_{\{i\}}(x)$ with the action-dependent passing probability $\alpha_{i,P}(x)$, for example $(1-c_Pp_i)^T$ in the independent-trap model. This probability is still convex in $x$, so \cref{thm:limited} (both parts), \cref{prop:posterior,thm:value,prop:hiddenlb,prop:certificate} hold with $G(\mu)=\min_x\max_{(i,P)}\sum_C\mu(C)w_{C,i,P}\,\alpha_{i,P}(x)$, whereas \cref{lem:waterfill,lem:powermean} and parts 2 and 3 of \cref{thm:limits} use a common $c$. The numerical results use the common $c$ of \cref{ass:detect}.

\section{The value of information}
\label{sec:rd}

For a distribution $\mu$ on $\cC$, let $u_\mu$ be the server-side profile $u_{\mu,i}=\max_P\sum_C\mu(C)w_{C,i,P}$ and define
\begin{align}
g(\mu)&=\min_{x\in\cX}\sum_C\mu(C)V(x,w_C),\label{eq:gdef}\\
G(\mu)&=\min_{x\in\cX}\max_iu_{\mu,i}\,\alpha_{\{i\}}(x)=V^\star(u_\mu).\label{eq:Gdef}
\end{align}

\begin{proposition}[Posterior representation]
\label{prop:posterior}
For every rule with optimal placements for its labels, $\Cinf=\sum_\ell q_\ell\,g(\mu_\ell)$ and $\Clim=\sum_\ell q_\ell\,G(\mu_\ell)$. Conversely, every finite family $(q_k,\mu_k)$ with $q_k>0$ and $\sum_kq_k\mu_k=\pi$ arises from the rule $Q(k\mid C)=q_k\mu_k(C)/\pi(C)$, whose leakage is $H(\pi)-\sum_kq_kH(\mu_k)$.
\end{proposition}

\begin{proof}
The contribution of label $\ell$ to \cref{eq:cinf} is $q_\ell\sum_C\mu_\ell(C)V(x_\ell,w_C)$ and to \cref{eq:clim} it is $q_\ell\max_iu_{\mu_\ell,i}\alpha_{\{i\}}(x_\ell)$; minimize over $x_\ell$. The converse channel sums to one because the posteriors average to $\pi$.
\end{proof}

\begin{proposition}[Shape of the two costs]
\label{prop:shape}
(1) $g$ in \cref{eq:gdef} is concave. (2) $G\le g$, with equality at point masses. (3) $\lvert G(\mu)-G(\nu)\rvert\le\Lambda\,\dTV(\mu,\nu)$ with $\Lambda=\max_a(\max_Cw_{C,a}-\min_Cw_{C,a})\le1$. (4) $G(\pi)$ is attained by (generalized) water-filling on the class profile $u_\pi$.
\end{proposition}

\begin{proof}
(1) $g$ is a minimum of linear functions of $\mu$. (2) $u_{\mu,i}\le\sum_C\mu(C)w_{C,i}$ and a maximum of sums is at most the sum of maxima; for a point mass $u_\mu=w_C$. (3) For each action, $\lvert\sum_C(\mu-\nu)(C)w_{C,a}\rvert\le\dTV(\mu,\nu)\Lambda$ because the weights sum to zero; a maximum over $P$ preserves this bound, and $V^\star$ is 1-Lipschitz in the maximum norm because $\alpha\le1$. (4) is \cref{eq:Gdef} at $\mu=\pi$ with \cref{lem:waterfill,lem:gwf}.
\end{proof}

Revealing information thus never hurts in the informed model, whereas against a blind server it concentrates both the client's traps and the server's aim: $G$ is neither concave nor convex in general (\cref{fig:exact}).

\begin{definition}[Optimal costs]
\label{def:DR}
$\Dinf(R)$ and $\Dlim(R)$ are the infima of $\Cinf$ and $\Clim$ over rules with $I(C;L)\le R$. Let $D_0=g(\pi)$, $\Dfull=\sum_C\pi(C)V^\star(w_C)$ and $G_0=G(\pi)$.
\end{definition}

\begin{theorem}[Value of information against a blind server]
\label{thm:value}
(1) The best leak-limited cost over all rules, $\inf_R\Dlim(R)$ in the notation of \cref{def:DR}, is $\breve G(\pi)$, attained with at most $|\cC|$ labels; computation-dependent placement improves on the best leak-free placement if and only if $\breve G(\pi)<G(\pi)$. (2) For every rule with optimal placements,
\begin{multline}
\lvert\Clim-G(\pi)\rvert\le\Lambda\sum_\ell q_\ell\dTV(\mu_\ell,\pi)\\
\le\Lambda\sqrt{I(C;L)\ln2/2}.
\label{eq:lip}
\end{multline}
\end{theorem}

\begin{proof}
(1) follows from \cref{prop:posterior} and \cref{sec:info}. (2) follows from \cref{prop:shape}(3), Pinsker's and Jensen's inequalities and $\sum_\ell q_\ell D_{\mathrm{KL}}(\mu_\ell\|\pi)=I(C;L)\ln2$.
\end{proof}

The bound of \cref{eq:lip} shows that the value of information is controlled by the spread of the damage and vanishes with the leakage at rate at most $\sqrt R$; it is general and loose. A sharper, computable bound comes from hidden labels. If the label is hidden and $\kappa=0$, the simulated view does not depend on the label, the action is independent of $(C,L)$, and the argument of \cref{thm:limited} bounds every single-position server by
\begin{multline}
\Chid(Q,x)=\max_{(i,P)}\sum_C\pi(C)\sum_\ell Q(\ell\mid C)\\
\times w_{C,i,P}\,\alpha_{\{i\}}(x_\ell).
\label{eq:chid}
\end{multline}

\begin{proposition}[Cost of a hidden label]
\label{prop:hidden}
For deterministic labels $L=C$, minimizing \cref{eq:chid} over $\{x_C\}$ is a convex program whose value $H^\star$ is at most $G(\pi)$.
\end{proposition}

\begin{proof}
\Cref{eq:chid} is a maximum of functions convex in each $x_C$. Equal placements recover the leak-free cost.
\end{proof}

\begin{proposition}[Hidden-label bound on the value of information]
\label{prop:hiddenlb}
Every announced rule satisfies $\Clim(Q,x)\ge H^\star$; hence $\breve G(\pi)\ge H^\star$. For every distribution $\lambda$ on $\cA$, $H^\star\ge\sum_C\pi(C)\min_{x\in\cX}\sum_{(i,P)}\lambda_{i,P}w_{C,i,P}\alpha_{\{i\}}(x)$.
\end{proposition}

\begin{proof}
A sum over labels of maxima is at least the maximum of the sum, so $\Clim\ge\Chid$. Let $\bar x_C=\sum_\ell Q(\ell\mid C)x_\ell\in\cX$. By convexity of $\alpha_{\{i\}}$, $\sum_\ell Q(\ell\mid C)\alpha_{\{i\}}(x_\ell)\ge\alpha_{\{i\}}(\bar x_C)$, so $\Chid(Q,x)$ is at least the hidden cost of $L=C$ with placements $\bar x_C$. The last claim is weak duality: replacing the maximum over actions by an average under $\lambda$ and minimizing each $x_C$ separately can only lower the value.
\end{proof}

For the independent-trap model, the inner minimum of \cref{prop:hiddenlb} separates over positions after relaxing the simplex constraint with a multiplier and is solved in closed form; optimizing $\lambda$ by exponentiated gradient then gives a certified lower bound on $H^\star$, which together with a primal solution brackets the value of information of every announced rule.

The informed model has a classical structure. With source $C\sim\pi$, reproductions $x\in\cX$ and distortion $V(x,w_C)$, $\Dinf$ is the one-shot distortion-rate function of Shannon's fidelity criterion \cite{shannon1959coding}, because a rule induces the placement $x_L$ with $I(C;x_L)\le I(C;L)$ and every conditional law of finite support defines a rule. $\Dlim$ is not of this form, because the server's best response couples all computations sharing a label.

\begin{proposition}[Basic properties]
\label{prop:DR}
$\Dinf$ and $\Dlim$ are non-increasing and convex, $\Dinf(0)=D_0$, $\Dlim(0)=G_0$, and $\Dinf(R)\ge\Dfull$ with equality for $R\ge H(\pi)$.
\end{proposition}

\begin{proof}
For convexity, a public coin independent of $C$ selects one of two rules; the leakage of the combined label is at most the mixture of the leakages and both costs mix linearly. Zero leakage forces every posterior to equal $\pi$.
\end{proof}

\begin{theorem}[Limit on the informed gain]
\label{thm:pinsker}
With $\Delta=\max_C(\|w_C\|_\infty-V^\star(w_C))$, $\Dinf(R)\ge\max\{\Dfull,D_0-\Delta\sqrt{R\ln2/2}\}$.
\end{theorem}

\begin{proof}
Let $\bar q=\sum_C\pi(C)Q_C$. For each $C$, $f_C(\ell)=V(x_\ell,w_C)$ ranges over an interval of length at most $\Delta$, so $\Ex_{Q_C}f_C\ge\Ex_{\bar q}f_C-\Delta\dTV(Q_C,\bar q)$, and $\sum_C\pi(C)\Ex_{\bar q}f_C\ge D_0$. Pinsker's and Jensen's inequalities complete the proof.
\end{proof}

Both optimal costs can be bounded with certified precision for small classes. For deterministic rules, partitions $\mathcal P$ of $\cC$, the leakage is the entropy of the class sizes and the costs are $\sum_{S\in\mathcal P}\pi(S)f(\pi_S)$ with $f\in\{g,G\}$; \cref{alg:greedy} traces partitions by greedy merging with local search, and every point it returns is achievable. Randomized informed rules are traced by \cref{alg:ba}, which alternates the Blahut--Arimoto label update \cite{blahut1972computation,arimoto1972algorithm} with an exact placement update and never increases the Lagrangian \cite{csiszar1984information}.

\begin{algorithm}[!htbp]
\caption{Deterministic label classes by greedy merging}
\label{alg:greedy}
\small
\begin{algorithmic}[1]
\Require profiles, prior $\pi$, class cost $f\in\{g,G\}$, local moves $n_{\mathrm{ls}}$
\State $\mathcal P\gets\{\{C\}:C\in\cC\}$; record $(H(\mathcal P),\sum_{S}\pi(S)f(\pi_S))$
\While{$|\mathcal P|>1$}
\State merge the pair of classes whose union gives the lowest cost
\State repeat $n_{\mathrm{ls}}$ times: move a random member to another class, keep the move if the cost decreases
\State record the point
\EndWhile
\end{algorithmic}
\end{algorithm}

\begin{algorithm}[!htbp]
\caption{Achievable points of $\Dinf(R)$}
\label{alg:ba}
\small
\begin{algorithmic}[1]
\Require profiles, $\pi$, slope $s>0$, placements $\{x_\ell\}$, marginal $q$
\For{$r=1,\dots,r_{\max}$}
\State $Q(\ell\mid C)\propto q_\ell\,e^{-sV(x_\ell,w_C)}$; \ $q_\ell\gets\sum_C\pi(C)Q(\ell\mid C)$
\State $x_\ell\gets\arg\min_x\sum_C\pi(C)Q(\ell\mid C)V(x,w_C)$
\EndFor
\State \Return $I(C;L)$ and $\Cinf(Q,x)$
\end{algorithmic}
\end{algorithm}

\begin{proposition}[Computable upper and lower bounds]
\label{prop:grid}
Let $\{v\}$ be the vertices of a triangulation of the simplex of distributions on $\cC$, $e$ the largest gap between $H$ and its linear interpolation over a cell, and $h$ the largest total-variation diameter of a cell. With $\mathrm{LP}_f(h')=\min\{\sum_vr_vf(v):r\ge0,\sum_vr_v=1,\sum_vr_vv=\pi,\sum_vr_vH(v)\ge h'\}$,
\begin{align*}
\mathrm{LP}_g(H(\pi)-R-e)&\le\Dinf(R),\\
\mathrm{LP}_G(H(\pi)-R-e)-\Lambda h&\le\Dlim(R),
\end{align*}
and $\Dinf(R)\le\mathrm{LP}_g(H(\pi)-R)$, $\Dlim(R)\le\mathrm{LP}_G(H(\pi)-R)$.
Without the entropy constraint the same programs bound $\breve G(\pi)$.
\end{proposition}

\begin{proof}
Upper bounds are feasible families. For the lower bounds, write each posterior in barycentric coordinates of its cell; concavity of $g$, \cref{prop:shape}(3) for $G$, and the definition of $e$ show that the aggregated weights are feasible for the relaxed program.
\end{proof}

\section{Conditions for a benefit from tailoring}
\label{sec:when}

\Cref{thm:value} decides whether information helps for a given class but does not say why. This section gives conditions in terms of the profiles and the detection strength.

\begin{proposition}[Regret certificate]
\label{prop:certificate}
For any distribution $\lambda$ on $\cA$ and any placement $x\in\cX$, every announced or hidden rule has leak-limited cost at least
\begin{equation}
\sum_{(i,P)}\lambda_{i,P}\,\bar w_{i,P}\,\alpha_{\{i\}}(x)-\sum_C\pi(C)\,\delta_C,
\label{eq:cert}
\end{equation}
where $\bar w_{i,P}=\sum_C\pi(C)w_{C,i,P}$ and $\delta_C=\sum_a\lambda_aw_{C,a}\alpha_{\{i\}}(x)-\min_{x'}\sum_a\lambda_aw_{C,a}\alpha_{\{i\}}(x')\ge0$, with $a=(i,P)$, is the regret of $x$ for computation $C$ against the attack distribution $\lambda$. If $(x^\star,\lambda^\star)$ is a saddle point of the leak-free problem $\min_x\max_a\bar w_a\alpha_{\{i\}}(x)$, the first term equals $G(\pi)$, and the value of information is at most $\sum_C\pi(C)\delta_C$.
\end{proposition}

\begin{proof}
By \cref{prop:hiddenlb}, every rule costs at least $\sum_C\pi(C)\min_{x'}\sum_a\lambda_aw_{C,a}\alpha_{\{i\}}(x')$, which equals \cref{eq:cert} by the definition of $\delta_C$. The leak-free problem has value $\min_x\max_iu_{\pi,i}\alpha_{\{i\}}(x)=G(\pi)$; it is convex in $x$ and linear in $\lambda$ over compact convex sets, so a saddle point exists, and there the first term equals the value.
\end{proof}

\begin{corollary}[Proportional profiles]
\label{cor:proportional}
In the independent-trap model, let $p^\star$ be the water-filling placement of $u_\pi$ with active set $A=\{i:p^\star_i>0\}$, suppose $p^\star_i<1$ on $A$, and let $P^\star_i$ maximize $\bar w_{i,P}$. If for every $C$ there is $\gamma_C\ge0$ with $w_{C,i,P^\star_i}=\gamma_Cu_{\pi,i}$ for all $i\in A$, then $\delta_C=0$ for all $C$, and the leak-free placement is optimal among all announced and hidden rules.
\end{corollary}

\begin{proof}
On $A$ the water level $u_{\pi,i}(1-cp^\star_i)^T=G(\pi)$ is equalized, and $\lambda^\star_i\propto1/(u_{\pi,i}(1-cp^\star_i)^{T-1})$ on the actions $(i,P^\star_i)$, $i\in A$, satisfies the Karush--Kuhn--Tucker conditions of $\min_p\sum_i\lambda^\star_iu_{\pi,i}(1-cp_i)^T$ at $p^\star$, so $(p^\star,\lambda^\star)$ is a saddle point. Replacing $u_{\pi,i}$ by $\gamma_Cu_{\pi,i}$ scales these conditions, so $p^\star$ also minimizes $\sum_i\lambda^\star_iw_{C,i,P^\star_i}(1-cp_i)^T$, and $\delta_C=0$.
\end{proof}

Proportionality on the active set says that the computations differ only in overall scale where the server would attack; the certificate quantifies the deviation from it. The next results explain the dependence on detection strength. For $x\in(0,\infty)^A$ and $r<0$ let $M_r(x)=(|A|^{-1}\sum_{i\in A}x_i^r)^{1/r}$ be the power mean.

\begin{lemma}[Power-mean bound]
\label{lem:powermean}
In the independent-trap model, for every positive profile $u$ and every nonempty $A\subseteq[N]$, $V^\star(u)\ge(1-c/|A|)^TM_{-1/T}(u_A)$. Equality holds if $A$ is the \emph{uncapped active set} of $u$, that is, if the water-filling placement of $u$ satisfies $0<p_i<1$ for $i\in A$ and $p_i=0$ otherwise. For $A=[N]$ this is the case if and only if the equalizing placement $p_i=(1-(v/u_i)^{1/T})/c$ with $v=(1-c/N)^TM_{-1/T}(u)$ lies in $[0,1]^N$; we then call $u$ \emph{fully active}.
\end{lemma}

\begin{proof}
Let $v=(1-c/|A|)^TM_{-1/T}(u_A)$ and suppose some $p\in\simplex$ had $u_i(1-cp_i)^T<v$ for all $i\in A$. Then $p_i>(1-(v/u_i)^{1/T})/c$ on $A$, and summing gives $1\ge\sum_{i\in A}p_i>(|A|-v^{1/T}\sum_{i\in A}u_i^{-1/T})/c=1$, a contradiction. If $A$ is the uncapped active set, the water-filling placement equalizes $u_i(1-cp_i)^T=V^\star(u)$ on $A$ \cite[Prop.~6]{mohamed2026where}, so $p_i=(1-(V^\star(u)/u_i)^{1/T})/c$ there, and $\sum_{i\in A}p_i=1$ gives $V^\star(u)=(1-c/|A|)^TM_{-1/T}(u_A)$. For $A=[N]$, the equalizing placement sums to one by the choice of $v$, so if it lies in $[0,1]^N$ it is feasible and attains $v$. Conversely, if $V^\star(u)=v$, an optimal $p$ satisfies $p_i\ge(1-(v/u_i)^{1/T})/c$ for all $i$, and since both sides sum to one, $p$ is the equalizing placement, which therefore lies in $[0,1]^N$.
\end{proof}

For $T=1$ this is the closed form $v_k=(k-c)/\sum_{i\le k}u_i^{-1}$ of Ref.~\cite[Thm.~1]{mohamed2026where}. Let $\Dfull=\sum_C\pi(C)V^\star(w_C)$ be the cost of full tailoring, which is the same in both models, and $\bar w_\pi=\sum_C\pi(C)w_C\ge u_\pi$.

\begin{theorem}[Weak- and strong-detection limits]
\label{thm:limits}
In the independent-trap model with positive profiles:
\begin{enumerate}
\item \emph{(Weak detection.)} For every $\mu$, $(1-c)^T\|u_\mu\|_\infty\le G(\mu)\le\|u_\mu\|_\infty$. Every announced or hidden rule costs at least $(1-c)^TG(\pi)$, so the relative value of information is at most $1-(1-c)^T\le Tc$, and
\begin{equation*}
(1-c)^T\rho_{\mathrm{weak}}\le\Dfull/G(\pi)\le\rho_{\mathrm{weak}}/(1-c)^T,
\end{equation*}
with $\rho_{\mathrm{weak}}=\sum_C\pi(C)\|w_C\|_\infty/\|u_\pi\|_\infty\ge1$.
\item \emph{(Common active set.)} If every $w_C$ and $u_\pi$ have the same uncapped active set $A$, then with $r=-1/T$ and all power means taken over $A$
\begin{equation*}
\frac{\Dfull}{G(\pi)}=\underbrace{\frac{\sum_C\pi(C)M_r(w_{C,A})}{M_r(\bar w_{\pi,A})}}_{h_T\le1}\cdot\underbrace{\frac{M_r(\bar w_{\pi,A})}{M_r(u_{\pi,A})}}_{a_T\ge1}.
\end{equation*}
$h_T=1$ if and only if all $w_C$ are proportional on $A$, and $a_T=1$ if and only if $u_\pi=\bar w_\pi$ on $A$, that is, at every position of $A$ one Pauli type maximizes $w_{C,i,P}$ for every computation.
\item \emph{(Strong detection.)} For all $T\ge T_0$, with $T_0$ given below, every $w_C$ and $u_\pi$ is fully active, so part 2 applies with $A=[N]$, and as $T\to\infty$ the power means tend to geometric means, $\Dfull/G(\pi)\to\rho_{\mathrm{strong}}=h_\infty a_\infty$.
\end{enumerate}
\end{theorem}

\begin{proof}
(1) $(1-c)^T\le(1-cp_i)^T\le1$ gives the bounds on $G$ and, applied to each $w_C$, on $\Dfull$. Let $a^\star=(i^\star,P^\star)$ maximize $\bar w_a$, so that $\bar w_{a^\star}=\|u_\pi\|_\infty$. \Cref{prop:hiddenlb} with $\lambda$ the point mass on $a^\star$ gives, for every announced or hidden rule, a cost of at least $\sum_C\pi(C)\min_xw_{C,a^\star}\alpha_{\{i^\star\}}(x)\ge(1-c)^T\|u_\pi\|_\infty\ge(1-c)^TG(\pi)$. $\rho_{\mathrm{weak}}\ge1$ because a maximum of averages is at most the average of maxima. (2) By \cref{lem:powermean}, $\Dfull=(1-c/|A|)^T\sum_C\pi(C)M_r(w_{C,A})$ and $G(\pi)=(1-c/|A|)^TM_r(u_{\pi,A})$. For $r<1$ the power mean is concave and positively homogeneous, so $\sum_C\pi(C)M_r(w_C)\le M_r(\bar w_\pi)$, with equality only for proportional profiles (the equality case of the reverse Minkowski inequality \cite{hardy1952inequalities}); it is non-decreasing in each coordinate and strictly increasing for positive arguments, so $u_\pi\le\bar w_\pi$ gives $a_T\ge1$ with equality only if $u_\pi=\bar w_\pi$ on $A$. (3) For $T_0$, let $q$ be the largest ratio $\max_ix_i/\min_ix_i$ over $x\in\{w_C\}\cup\{u_\pi\}$. Since $\min x\le M_r(x)\le\max x$, full activity of $x$ holds when $(1-c/N)^T\le1/q$ and, for $c<1$, $((1-c/N)/(1-c))^T\ge q$, which both hold for $T\ge T_0=\ln q/\min\{-\ln(1-c/N),\ \ln\frac{1-c/N}{1-c}\}$ (the second term is infinite for $c=1$). Finally $M_{-1/T}(x)\to\exp(|A|^{-1}\sum_i\ln x_i)$ as $T\to\infty$.
\end{proof}

\Cref{thm:limits} explains how detection strength changes the comparison. With weak detection, the placement barely matters, the cost is the damage the server can aim at, and aiming is easier with more information: full tailoring loses the factor $\rho_{\mathrm{weak}}$ and the leak-free placement is nearly optimal. When the profiles share an uncapped active set, and in particular under strong detection, where every position receives traps, the cost becomes a power mean of the profile on that set, which is concave; tailoring then gains the heterogeneity factor $h_T$ but pays the Pauli-ambiguity factor $a_T$, because a leak-free placement leaves the server uncertain about which Pauli type to use. Under the conservative model of \cref{prop:conservative}, $a_T=1$ and full tailoring strictly helps in the strong-detection regime unless the profiles are proportional. The Pauli-ambiguity factor depends on the damage measure through the per-Pauli profiles: for a different measured observable or measurement basis, the most damaging Pauli type at a position, and hence $a_T$, can change. \Cref{prop:certificate} holds in every detection model of \cref{sec:model}. Part 1 holds in every realizable model, since $\alpha_{\{i\}}=(1-c\,m_i)^T\in[(1-c)^T,1]$ there as well. Parts 2 and 3 use the closed form of \cref{lem:powermean} and are proved only for the independent-trap model. Finally, the theorem compares full tailoring with the leak-free placement; a partial rule can improve on both, and \cref{sec:num-transition} reports such cases.

\section{Worst-case leakage: label privacy}
\label{sec:privacy}

Mutual information averages over the prior. A worst-case notion bounds every pair of computations.

\begin{definition}[$\varepsilon$-label privacy]
\label{def:priv}
A rule is $\varepsilon$-label private if $Q(\ell\mid C)\le e^{\varepsilon}Q(\ell\mid C')$ for all $C,C'$ and $\ell$. $\Dpriv(\varepsilon)$ and $D_{\mathrm{lim,priv}}(\varepsilon)$ are the infima of $\Cinf$ and $\Clim$ over such rules.
\end{definition}

This is local differential privacy with every pair of computations as neighbors, and the following facts are those established for it by Kairouz, Oh and Viswanath \cite{kairouz2016extremal}, stated in our notation.

\begin{lemma}[Pairwise advantage]
\label{lem:tv}
Under \cref{def:priv}, $\dTV(Q_C,Q_{C'})\le\tanh(\varepsilon/2)$, so by \cref{thm:leak} the server's advantage for any pair is at most $\tanh(\varepsilon/2)+2\kappa$.
\end{lemma}

\begin{proof}
With $A=\{\ell:Q_C(\ell)>Q_{C'}(\ell)\}$, $a=Q_C(A)$ and $b=Q_{C'}(A)$, the ratio condition gives $a\le e^\varepsilon b$ and $1-b\le e^\varepsilon(1-a)$, whose maximum of $a-b$ is $\tanh(\varepsilon/2)$.
\end{proof}

\begin{proposition}[Privacy in terms of posteriors]
\label{prop:Peps}
A rule is $\varepsilon$-label private if and only if every posterior with $q_\ell>0$ lies in $P_\varepsilon=\{\mu:\mu(C)/\pi(C)\le e^{\varepsilon}\mu(C')/\pi(C')\ \forall C,C'\}$. For $\varepsilon>0$ the vertices of $P_\varepsilon$ are the $2^{|\cC|}-2$ distributions $v_S$, one per nonempty proper $S\subset\cC$, with $v_S(C)/\pi(C)$ equal to $e^\varepsilon a_S$ on $S$ and $a_S$ off $S$.
\end{proposition}

\begin{proof}
$\mu_\ell(C)/\pi(C)=Q(\ell\mid C)/q_\ell$, so the ratio constraints coincide. In coordinates $r_C=\mu(C)/\pi(C)$, a point whose coordinates take a value strictly between $\min r$ and $e^\varepsilon\min r$, or are all equal, can be perturbed in two directions; the remaining points take exactly two values on nonempty sets.
\end{proof}

\begin{theorem}[Exact informed optimum under label privacy]
\label{thm:privexact}
$\Dpriv(\varepsilon)=\min\{\sum_S\lambda_Sg(v_S):\lambda\ge0,\sum_S\lambda_S=1,\sum_S\lambda_Sv_S=\pi\}$, attained by $Q(v_S\mid C)=\lambda_Sv_S(C)/\pi(C)$.
\end{theorem}

\begin{proof}
Posteriors of private rules lie in $P_\varepsilon$; writing each as a convex combination of vertices and using concavity of $g$ gives feasible weights with no larger cost. The stated channel has the vertices as posteriors and is private by \cref{prop:Peps}.
\end{proof}

\Cref{alg:priv} enumerates the vertices and solves this program. Two bounds hold for any class.

\begin{algorithm}[!htbp]
\caption{Exact informed optimum under $\varepsilon$-label privacy}
\label{alg:priv}
\small
\begin{algorithmic}[1]
\Require profiles, prior $\pi$, $\varepsilon>0$
\For{each nonempty proper $S\subset\cC$}
\State $a_S\gets1/(\pi(\cC\setminus S)+e^\varepsilon\pi(S))$; \ $v_S(C)\gets\pi(C)\,a_S\,e^{\varepsilon[C\in S]}$
\State $g(v_S)\gets\min_x\Ex_{C\sim v_S}V(x,w_C)$
\EndFor
\State solve the linear program of \cref{thm:privexact}; \Return $\Dpriv(\varepsilon)$ and the rule
\end{algorithmic}
\end{algorithm}

\begin{corollary}[Limit on the recoverable informed gain]
\label{cor:simple}
$\Dpriv(\varepsilon)\ge\Dfull+e^{-\varepsilon}(D_0-\Dfull)$: a private rule recovers at most a fraction $1-e^{-\varepsilon}$ of the informed tailoring gain.
\end{corollary}

\begin{proof}
Averaging the ratio condition gives $Q(\ell\mid C)\ge e^{-\varepsilon}\bar q_\ell$; apply it to $V(x_\ell,w_C)-V^\star(w_C)\ge0$ and use $\sum_\ell\bar q_\ell\Ex_CV(x_\ell,w_C)\ge D_0$.
\end{proof}

\begin{proposition}[Leak-limited cost under label privacy]
\label{prop:privlim}
Every $\varepsilon$-label private rule with optimal placements satisfies $\lvert\Clim-G(\pi)\rvert\le\Lambda\tanh(\varepsilon/4)$.
\end{proposition}

\begin{proof}
$\dTV(\cdot,\pi)$ is convex, so its maximum over $P_\varepsilon$ is at a vertex $v_S$; with $s=\pi(S)$, $\dTV(v_S,\pi)=s(1-s)(e^\varepsilon-1)/(1-s+se^\varepsilon)$, whose maximum over $s\in[0,1]$, at $s=1/(1+e^{\varepsilon/2})$, is $\tanh(\varepsilon/4)$. Apply \cref{eq:lip}.
\end{proof}

\section{Several positions, repeated use and hidden labels}
\label{sec:repeated}

\subsection{Deviations on several positions}
\label{sec:robust}

For deviations on a support $S$, the largest damage consistent with a profile $w$ over monotone subadditive damage functions is $\min\{1,w(S)\}$ \cite[Lemma~2]{mohamed2026where}, which gives the robust objective of Ref.~\cite{mohamed2026where} with $T$ rounds.

\begin{proposition}[Robust costs]
\label{prop:robust}
Against an informed server the worst-case undetected damage is $\Vrob(x,w)=\max_{S\neq\emptyset}\min\{1,w(S)\}\,\alpha_S(x)$, convex in $x$. Suppose that the damage of a Pauli string with components $P_i$ on $S$ is at most $\min\{1,\sum_{i\in S}w_{C,i,P_i}\}$ (Pauli-resolved subadditivity). Then against a leak-limited server with posterior $\mu$ that chooses a support and a Pauli string, the cost of a posterior is at most
\begin{equation}
G_{\mathrm{rob}}(\mu)=\min_x\max_{S\ne\emptyset}\sum_C\mu(C)\min\{1,w_C(S)\}\,\alpha_S(x).
\label{eq:grob}
\end{equation}
\end{proposition}

\begin{proof}
Convexity follows from that of $\alpha_S$. By assumption the damage of $C$ is at most $\min\{1,\sum_{i\in S}w_{C,i,P_i}\}\le\min\{1,w_C(S)\}$; take the posterior average and maximize.
\end{proof}

Because $G_{\mathrm{rob}}$ is only an upper bound on the leak-limited cost, the results of \cref{sec:rd,sec:when} carry over to it as statements about this bound, not about the exact multi-position cost; \cref{eq:grob} is the conservative counterpart of \cref{prop:conservative}, because an exact Pauli-resolved treatment would maximize over $4^{|S|}$ strings. We minimize both costs over the $2^N-1$ supports by constraint generation, in the manner of the column generation of Ref.~\cite[Alg.~1]{mohamed2026where}: a convex problem over an active family of supports is solved, the most violated support is added, and the loop stops when no support exceeds the epigraph variable by more than a tolerance.

\subsection{Repeated sessions and iterative delegation}
\label{sec:iterative}

\begin{proposition}[Leakage over repeated sessions]
\label{prop:compose}
Let $L_1,\dots,L_k$ be the labels of $k$ sessions of one computation. If they are drawn independently from $Q_C$, $I(C;L_1,\dots,L_k)\le k\,I(C;L)$ and the sequence is $k\varepsilon$-label private for an $\varepsilon$-private rule; if one label is drawn and reused, the leakage stays $I(C;L)$ and the parameter $\varepsilon$; for deterministic rules the two coincide.
\end{proposition}

\begin{proof}
$I(C;L^k)=H(L^k)-\sum_jH(L_j\mid C)\le\sum_j[H(L_j)-H(L_j\mid C)]$ by conditional independence and subadditivity, and likelihood ratios multiply. A reused label is one label.
\end{proof}

Randomized labels must therefore be cached and bound to the computation. In iterative algorithms the client delegates one execution per iteration and stops at a data-dependent iteration $\tau$. Ref.~\cite[Thm.~2]{mohamed2026stopping} shows that, with fresh one-time pads, the server's advantage from the execution count equals the total-variation distance between stopping-time laws, and that a fixed public budget $B$ with dummy executions removes this channel \cite[Prop.~15]{mohamed2026stopping}; that analysis assumes an honest-but-curious server. We do not revisit that channel. Within a fixed budget, the placement becomes the remaining channel attributable to traps: iteration $t$ uses a placement $x_{L_t}$, and dummy executions also need placements.

\begin{assumption}[Fresh simulation per iteration]
\label{ass:fresh}
There is a channel $\Sim_1$ such that, conditional on $L^B=(L_1,\dots,L_B)$, the transcripts of the $B$ executions are independent of each other and of $(C,\tau)$, and the transcript of execution $t$ is $\Sim_1(\lambda_0,L_t)$, for real and dummy executions alike.
\end{assumption}

\Cref{ass:fresh} extends the fresh-randomness assumption and the one-time-pad factorization of Ref.~\cite[Assumption~1, Lemma~1]{mohamed2026stopping} to placements.

\begin{theorem}[Placement leakage within a fixed budget]
\label{thm:session}
Under \cref{ass:fresh} and a fixed public budget $B$:
\begin{enumerate}
\item $I(C;\View)\le I(C;L^B)$ and $\dtr(\View(C),\View(C'))\le\dTV(L^B_C,L^B_{C'})$.
\item \emph{(Session labels.)} If $L_t=(L,t)$ for one label $L\sim Q_C$ drawn before the first iteration, then $I(C;\View)\le I(C;L)$ for every $B$. If in addition the server is passive and honest aborts do not depend on the placement, then $I((C,\tau);\View)\le I(C;L)$.
\item \emph{(Per-iteration tailoring.)} Suppose the label is announced, real labels depend on the current parameters, and dummy executions use either a fixed label $\ell_d$ never used by real iterations, or the last real label, with consecutive real labels distinct. Then $\tau$ is a function of the view.
\end{enumerate}
\end{theorem}

\begin{proof}
(1) The view is obtained from $L^B$ by a channel independent of $C$. (2) $L^B$ is a function of $L$. By \cref{ass:fresh}, $I((C,\tau);\View)\le I((C,\tau);L)=I(C;L)+I(\tau;L\mid C)$, and for a passive server $\tau$ is independent of $L$ given $C$. (3) $\tau=\max\{t:L_t\ne\ell_d\}$ in the first case and one plus the number of label changes in the second.
\end{proof}

Part 2 needs passivity: a deviating server can make outcomes, and hence $\tau$, depend on the label through its deviation and through aborts. Part 3 shows that a fixed budget does not protect $\tau$ when placements follow the optimizer; the remedy is a label fixed per session with a public schedule $x_{\ell,t}$, which may change with $t$ because $t$ is public.

\subsection{Hidden labels and probing}
\label{sec:probe}

A hidden label requires that the protocol conceal which of the rule's placements is used. Ref.~\cite{kapourniotis2022unifying} shows that a trappified scheme hides which canvas was used, but its leak contains the scheme, so a hidden label is covered only if all computations use the same scheme; for a computation-dependent mixture it remains an assumption. While a label stays hidden, the client can tailor while the server aims blindly (\cref{prop:hidden}). The advantage is temporary because the server can probe. We assume that the client continues to delegate after aborts, which is the regime of noise-robust protocols with honest abort rate $\eta>0$; with $\eta=0$ a single abort proves a deviation. A probe on $S$ aborts with probability
\begin{equation}
a_\ell(S)=1-(1-\eta)\,\alpha_S(x_\ell)
\label{eq:abort}
\end{equation}
given the label. Let $\Ch(x,y)=-\min_{s\in[0,1]}\ln(x^{1-s}y^s+(1-x)^{1-s}(1-y)^s)$ be the Chernoff information of two Bernoulli laws \cite{chernoff1952measure}. For a family $\mathcal S$ of probe sets, let $S^\star(\ell,\ell')$ maximize $\Ch(a_\ell(S),a_{\ell'}(S))$, $\Chmin$ the smallest such maximum over pairs and $\Sstar$ the set of maximizers.

\begin{theorem}[Identifying a hidden label]
\label{thm:probe}
With abort probabilities given by \cref{eq:abort}, a server that spends $m$ probes in round robin over $\Sstar$ and decodes by maximum likelihood, counting ties as errors, errs with probability at most $(K-1)\exp(-\lfloor m/|\Sstar|\rfloor\Chmin)$, where $K=|\cL|$.
\end{theorem}

\begin{proof}
For the true $\ell$ and an alternative $\ell'$ with log-likelihood ratio $\Upsilon$, Markov's inequality gives $\Pr_\ell[\Upsilon\ge0]\le\prod_j(a^{1-s}b^s+(1-a)^{1-s}(1-b)^s)$; each factor is at most one by H\"older's inequality; keep the probes at $S^\star(\ell,\ell')$, optimize $s$ and take a union bound.
\end{proof}

\begin{corollary}[Executions needed]
\label{cor:probe}
Probing one execution in every $1/\beta$, $n\ge|\Sstar|(\ln((K-1)/\delta)/\Chmin+1)/\beta$ executions give error at most $\delta$, up to rounding of the number of probes.
\end{corollary}

\begin{proposition}[Minimum number of probes]
\label{prop:fano}
Let $\mathrm{Cap}$ be the largest capacity, in bits, over all nonempty $S\subseteq[N]$ of the channel $\ell\mapsto\mathrm{Bernoulli}(a_\ell(S))$. For a uniform label, every strategy with $m$ probes errs with probability at least $1-(m\,\mathrm{Cap}+1)/\log_2K$.
\end{proposition}

\begin{proof}
With the server's private randomness $Z$, $I(\ell;Y^m)\le I(\ell;Y^m\mid Z)=\sum_jI(\ell;Y_j\mid Y^{j-1},Z)\le m\,\mathrm{Cap}$, since given the past and $Z$ each probe uses a fixed set; unprobed executions carry no information. Apply Fano's inequality.
\end{proof}

\begin{algorithm}[!htbp]
\caption{Adaptive probing of a hidden label}
\label{alg:probe}
\small
\begin{algorithmic}[1]
\Require abort probabilities $a_\ell(\{i\})$, probing rate $\beta$, executions $n$
\State $\mu_\ell\gets1/K$
\For{each execution}
\If{a coin with bias $\beta$ shows heads}
\State $i\gets\arg\max_i[h_2(\sum_\ell\mu_\ell a_\ell(i))-\sum_\ell\mu_\ell h_2(a_\ell(i))]$
\State deviate at $i$, observe abort $Y$, set $\mu_\ell\propto\mu_\ell a_\ell(i)^Y(1-a_\ell(i))^{1-Y}$
\EndIf
\EndFor
\State \Return $\arg\max_\ell\mu_\ell$ and $\log_2K-H(\mu)$
\end{algorithmic}
\end{algorithm}

An adaptive server can choose each probe by its expected information gain, a problem of testing with controlled observations \cite{chernoff1959sequential}; \cref{alg:probe} is the strategy we simulate, with $h_2$ the binary entropy. \Cref{prop:fano} covers it. Noise-robust protocols abort when the fraction of failed test rounds exceeds a threshold \cite{leichtle2021verifying}; this changes the abort probabilities but not the form of the two bounds.

\section{Evaluation}
\label{sec:numerics}

\subsection{Computation classes, damage and solvers}
\label{sec:setup}

\Cref{tab:experiments} lists the experiments. None repeats an experiment of Refs.~\cite{mohamed2026where,mohamed2026stopping}: Ref.~\cite{mohamed2026where} evaluated placements on random profiles and brickwork patterns without computation-dependent leakage, and Ref.~\cite{mohamed2026stopping} measured the leakage of the stopping time, which we do not measure here.

\begin{table}[!htbp]
\centering
\caption{Experiments in this paper. All are new; the last column names the result each one tests.}
\label{tab:experiments}
\small
\begin{tabularx}{\columnwidth}{@{}X l@{}}
\toprule
Experiment & Tests \\
\midrule
Rules under both server models, Ising class (\cref{tab:rules,fig:frontier}) & \cref{thm:limited,thm:value} \\
Four classes and six qubits (\cref{tab:classes}) & \cref{prop:hiddenlb} \\
Exact pairs and triples (\cref{fig:exact,tab:exact}) & \cref{prop:grid} \\
Detection sweep and limits (\cref{fig:transition,tab:limits}) & \cref{thm:limits,prop:certificate} \\
Realizable configurations (\cref{tab:realizable}) & \cref{lem:gwf} \\
Estimated class profile (\cref{fig:estimate}) & robustness of $G(\pi)$ \\
Label privacy (\cref{fig:privacy}) & \cref{thm:privexact,prop:privlim} \\
Several positions (\cref{fig:robust}) & \cref{prop:robust} \\
Repeated sessions, iterative labels (\cref{tab:compose}) & \cref{prop:compose,thm:session} \\
Probing a hidden label (\cref{fig:probing,tab:probe}) & \cref{thm:probe,prop:fano} \\
\bottomrule
\end{tabularx}
\end{table}

All classes use the same public circuit shape: four qubits and four layers of $R_Y$ and $R_Z$ rotations, each followed by a chain of $CZ$ gates \cite{kandala2017hardware}, giving $N=16$ positions; a six-qubit version of the Ising class ($N=24$) checks the dependence on system size. Each class has 16 instances with a uniform prior. The \emph{Ising} class contains variational eigensolvers \cite{peruzzo2014variational} for $H=\sum_iJ_iZ_iZ_{i+1}+\sum_i(h_iX_i+g_iZ_i)$ with $J_i\sim U(-1,1)$, $h_i\sim U(0,1.2)$, $g_i\sim U(-0.6,0.6)$. The \emph{XXZ} class targets $\sum_iJ_i(X_iX_{i+1}+Y_iY_{i+1}+\Delta_iZ_iZ_{i+1})+\sum_ih_iZ_i$ with $J_i\sim U(0.5,1.5)$, $\Delta_i\sim U(-1,1)$, $h_i\sim U(-0.5,0.5)$, and the \emph{MaxCut} class targets $\sum_{i<j}w_{ij}Z_iZ_j$ on the complete graph with $w_{ij}\sim U(0,1)$ plus fields in $U(-0.1,0.1)$. Parameters are trained with L-BFGS-B from three starts; the relative energy error is at most $\NmaxEgapPct\%$ (Ising), $\NegapXxz\%$ (XXZ) and $\NegapMaxcut\%$ (MaxCut), where some runs end in local minima, which does not matter for our purpose. The \emph{random} class draws all angles uniformly from $[0,2\pi)$. The damage $w_{C,i,P}$ is the total-variation change of the computational-basis output distribution when $P$ is inserted after the rotations at position $i$, computed exactly; at only \NpauliAgree\% of the positions of the Ising class does one Pauli type maximize the damage of all 16 instances, so the Pauli-resolved model differs materially from the per-position maximum. Unless stated otherwise $T=8$ and $c=1/2$ in the independent-trap model.

Placements are computed with \cref{alg:waterfill}, deterministic rules with \cref{alg:greedy}, randomized informed rules with \cref{alg:ba}, private rules with \cref{alg:priv}, and multi-position placements by constraint generation. Convex programs are solved in epigraph form with SLSQP \cite{kraft1988software,virtanen2020scipy} and linear programs with HiGHS \cite{virtanen2020scipy}. The hidden optimum of \cref{prop:hidden} is solved as a convex program in $16\times16$ variables, and its dual bound of \cref{prop:hiddenlb} by exponentiated gradient over the 48 actions. \Cref{tab:checks} reports solver checks; every number in the text is generated from the data by a script.

\begin{table}[!htbp]
\centering
\caption{Solver checks: largest absolute discrepancy. The first two compare with independent methods; restart checks rerun the same solver from random starts. Values are floored at $10^{-16}$.}
\label{tab:checks}
\small
\begin{tabularx}{\columnwidth}{@{}X l@{}}
\toprule
Water-filling vs generic constrained solver, $T=8$ & $\NchkWF$ \\
Water-filling vs exact linear program, $T=1$ & $\NchkLP$ \\
Weighted placement, 20 random restarts & $\NchkRS$ \\
Robust placement, 5 random restarts & $\NchkRob$ \\
\bottomrule
\end{tabularx}
\end{table}

\subsection{Single execution}
\label{sec:num-single}

\begin{figure}[!htbp]
\centering
\includegraphics[width=0.76\textwidth]{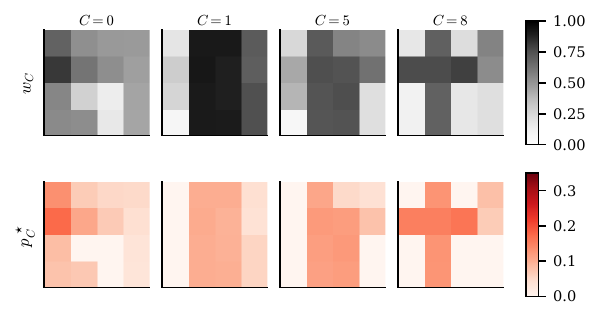}
\caption{Damage profiles $w_C$ (top, gray scale from 0 to 1) and water-filling placements (bottom, red scale from 0 to 0.35) for four Ising instances. Rows are layers and columns are qubits.}
\label{fig:profiles}
\end{figure}

\begin{figure}[!htbp]
\centering
\includegraphics[width=\textwidth]{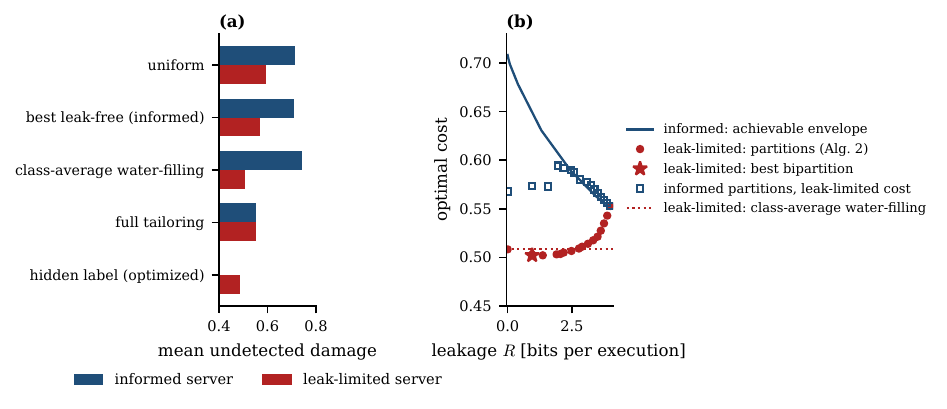}
\caption{Single execution, Ising class. (a) Mean undetected damage of five rules against an informed and a leak-limited server; the class-average placement and the hidden label are optimized for the leak-limited server, the best leak-free placement for the informed server. (b) Achievable optimal cost against leakage: lower convex envelope of informed rules; leak-limited partitions from \cref{alg:greedy} and the best bipartition; and the leak-limited cost of the informed partitions.}
\label{fig:frontier}
\end{figure}

\Cref{fig:profiles} shows that instances sharing the public circuit shape have different profiles and optimal placements. \Cref{fig:frontier,tab:rules} compare rules for the Ising class under both models.

Against an informed server the best leak-free placement improves on uniform placement by only \NrelFree\% ($\NVunif\to\NDzero$), full tailoring by \NrelTail\% (to $\NDfull$), and one bit recovers \NrecOne\% of that gain. Against a leak-limited server, uniform placement costs $\NLUnif$ and water-filling on the class profile $u_\pi$ costs $\NLFree$, \NLrelFree\% less, without leakage. Full tailoring costs $\NLFull$, \NLrelFull\% more than the class-average placement. The best partition found costs $\NLBestD$ ($\NLBestK$ classes, \NLBestR{} bits), and the best of all $2^{15}-1$ bipartitions $\NLBipD$ (\NLBipR{} bits), \NLrelBest\% below the leak-free optimum. The optimized hidden rule costs $\NLHidden$, and the dual bound of \cref{prop:hiddenlb} certifies $H^\star\ge\NLHiddenDual$, so no announced rule can improve on the class-average placement by more than \NLrelHidden\%; the regret certificate of \cref{prop:certificate} alone gives \NLrelCert\%. Rules optimized for one model do poorly in the other: the informed partition with four classes costs $\NXinfFourLim$ against a leak-limited server, and the class-average placement costs $\NIofLFree$ against an informed server. Charging the leak-limited server with the per-position maximum, as in \cref{prop:conservative}, raises the leak-free cost to $\NLCons$, \NLrelCons\% more; the comparison between rules is unchanged.

\begin{table}[!htbp]
\centering
\caption{Single-execution rules for the Ising class under both models. The hidden rule has no announced label.}
\label{tab:rules}
\small
\begin{tabular}{@{}lccc@{}}
\toprule
Rule & $R$ [bits] & Informed & Leak-limited \\
\midrule
Uniform & 0.00 & 0.711 & 0.594 \\
Best leak-free, informed & 0.00 & 0.708 & 0.568 \\
Class-average water-filling & 0.00 & 0.743 & 0.508 \\
Informed partition, $K=4$ & 1.95 & 0.627 & 0.594 \\
Informed randomized (\cref{alg:ba}) & 1.31 & 0.631 & 0.573 \\
Leak-limited bipartition & 0.95 & 0.754 & 0.502 \\
Leak-limited partition, $K=3$ & 1.37 & 0.735 & 0.502 \\
Full tailoring & 4.00 & 0.553 & 0.553 \\
\midrule
Hidden label, optimized & hidden & -- & 0.488 \\
\bottomrule
\end{tabular}

\end{table}

\Cref{tab:classes} repeats the comparison for all classes. Full tailoring reduces the informed cost by \NclsInfTailMin\% (MaxCut, whose outputs are nearly basis states and whose profiles are nearly flat) to \NclsInfTailMax\% (random angles). Against a leak-limited server it is worse than the class-average placement in every class, by \NclsFullMin\% to \NclsFullMax\%. The best partition found improves on the class-average placement by at most \NclsBestMax\%, and the certified bound allows at most \NclsVoIMax\%.

\begin{table}[!htbp]
\centering
\caption{All classes ($T=8$, $c=1/2$). Leak-limited ``free'' is water-filling on $u_\pi$; ``VoI'' is the improvement of the best partition found over it and the certified upper bound from \cref{prop:hiddenlb}.}
\label{tab:classes}
\small
\setlength{\tabcolsep}{4.5pt}
\begin{tabular}{@{}lcccccc@{}}
\toprule
& \multicolumn{2}{c}{Informed} & \multicolumn{4}{c}{Leak-limited} \\
\cmidrule(lr){2-3}\cmidrule(l){4-7}
Class & uniform & full & uniform & free & full & VoI \\
\midrule
Random-field Ising VQE & 0.711 & 0.553 & 0.594 & 0.508 & 0.553 (+8.8\%) & 1.2--4.1\% \\
XXZ chain VQE & 0.776 & 0.669 & 0.776 & 0.594 & 0.669 (+12.5\%) & 0.2--2.3\% \\
Weighted MaxCut VQE & 0.776 & 0.772 & 0.776 & 0.769 & 0.772 (+0.3\%) & 0.1--0.1\% \\
Random angles & 0.564 & 0.417 & 0.424 & 0.381 & 0.417 (+9.5\%) & 0.5--3.8\% \\
Ising, six qubits & 0.789 & 0.622 & 0.648 & 0.558 & 0.622 (+11.5\%) & 0.4--3.1\% \\
\bottomrule
\end{tabular}

\end{table}

\begin{figure}[!htbp]
\centering
\includegraphics[width=0.76\textwidth]{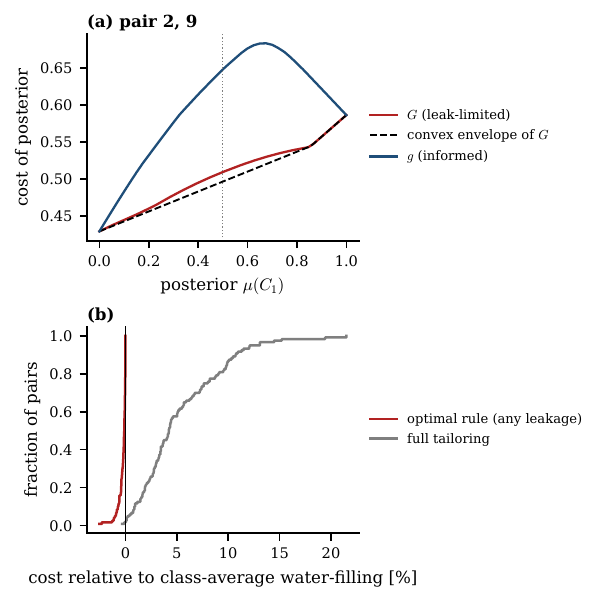}
\caption{Exact results for pairs of Ising instances. (a) Leak-limited $G$, its convex envelope and informed $g$ for the pair with the largest value of information; the optimum at $\mu=1/2$ is the envelope value. (b) Over all \NnPairs{} pairs, cumulative distribution of the cost of the optimal rule and of full tailoring relative to the class-average placement.}
\label{fig:exact}
\end{figure}

For small classes, \cref{prop:grid} determines the leak-limited optimum. For all \NnPairs{} pairs of Ising instances on a grid of $\NpairStepInv+1$ posteriors, upper and lower bounds on $\Dlim(R)$ and on $\breve G(1/2)$ differ by at most $\NpairLimGap$ (\cref{fig:exact,tab:exact}). Information helps by more than 0.1\% in \NpairHelpCount{} pairs, by \NpairHelpMean\% on average and at most \NpairHelpMax\%. Full tailoring is worse than the class-average placement in \NpairFullWorse{} pairs, by \NpairFullMean\% on average. For six random triples on a grid with $\NtripLimVert$ vertices, the achievable value of information is \NtripGainMin\% to \NtripGainMax\% and certified to be at most \NtripGainUbMax\%. In the informed model the same pairs recover on average \NpairMidRec\% of the informed gain at half a bit.

\begin{table}[!htbp]
\centering
\caption{Certified bounds for small Ising classes (\cref{prop:grid}). Informed gains are fractions of $D_0-\Dfull$ at $R=\frac12\log_2|\cC|$; leak-limited values are relative to $G_0$.}
\label{tab:exact}
\small
\begin{tabular}{@{}lcc@{}}
\toprule
 & Pairs & Triples \\
\midrule
Classes solved & \NnPairs & 6 \\
Largest gap, informed & $\NexactGapPairs$ & $\NexactGapTrip$ \\
Largest gap, leak-limited & $\NpairLimGap$ & $\NtripLimGap$ (envelope) \\
Mean informed gain & \NpairMidRec\% & \NtripMidRec\% \\
Leak-limited value of information & \NpairHelpMean\% (mean) & \NtripGainMin--\NtripGainMax\% \\
Full tailoring worse than leak-free & \NpairFullWorse{} of \NnPairs & \NtripFullWorse{} of 6 \\
\bottomrule
\end{tabular}
\end{table}

\subsection{When tailoring helps}
\label{sec:num-transition}

\begin{figure}[!htbp]
\centering
\includegraphics[width=\textwidth]{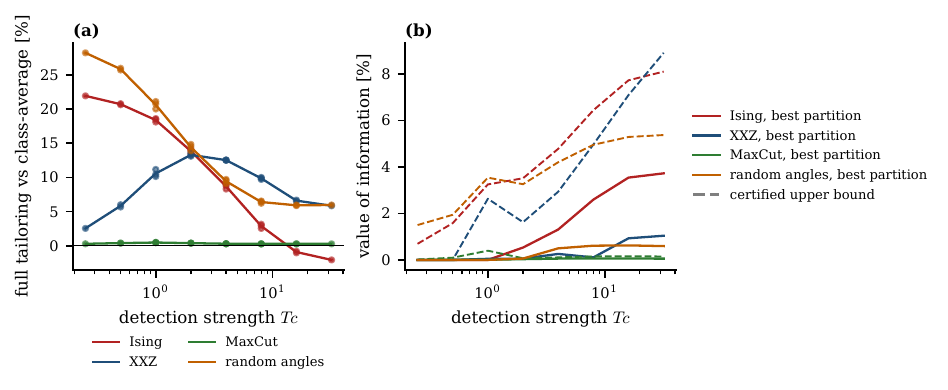}
\caption{Detection strength. (a) Cost of full tailoring relative to the class-average placement against $Tc$; dots are individual $(T,c)$ settings and lines their mean at each $Tc$. (b) Value of information: improvement of the best partition found (solid) and the certified upper bound of \cref{prop:certificate} (dashed), largest over the settings at each $Tc$.}
\label{fig:transition}
\end{figure}

\Cref{fig:transition} varies $T\in\{1,2,4,8,16,32\}$ and $c\in\{\frac14,\frac12,1\}$ for the four classes. The value of information grows with detection strength: the certified bound of \cref{prop:certificate} is at most \NtrVoIWeakMax\% for $Tc\le\frac12$ and reaches \NtrVoIStrongMax\% at $Tc=32$. For the Ising class full tailoring becomes better than the class-average placement only from $Tc=\NtrIsingFlip$; for XXZ and random angles it remains worse at $Tc=32$, and for MaxCut, whose profiles are nearly flat (every damage is at least 0.72), the value of information never exceeds \NtrMaxcutVoI\%. Partial rules can help where full tailoring does not: at $T=32$, $c=1$ the best partition found improves on the class-average placement by \NtrXxzBest\% for XXZ, while full tailoring is \NtrXxzFull\% worse, and for the Ising class the best partition gains \NtrIsingBest\% against \NtrIsingStrongFull\% for full tailoring.

\Cref{tab:limits} compares this with \cref{thm:limits}. The weak-detection ratio $\rho_{\mathrm{weak}}$ predicts the cost of full tailoring at $T=1$, $c=\frac14$ to within the factor $(1-c)^{\pm T}$ of the theorem, and at $T=32$, $c=1$ every profile is fully active, so the measured ratio is the power-mean ratio of \cref{thm:limits}(2), within 0.003 of its limit $\rho_{\mathrm{strong}}$. The decomposition $\rho_{\mathrm{strong}}=h\,a$ explains the difference between classes: all have a heterogeneity factor $h<1$, but for XXZ and random angles the Pauli-ambiguity factor $a$ outweighs it, whereas for the Ising class it does not.

\begin{table}[!htbp]
\centering
\caption{Cost of full tailoring relative to the class-average placement: limits of \cref{thm:limits} and measured values. $h=h_\infty$ and $a=a_\infty$ are the geometric-mean factors with $\rho_{\mathrm{strong}}=ha$.}
\label{tab:limits}
\small
\begin{tabular}{@{}lcccccc@{}}
\toprule
& \multicolumn{2}{c}{Weak detection} & \multicolumn{4}{c}{Strong detection} \\
\cmidrule(lr){2-3}\cmidrule(l){4-7}
Class & $\rho_{\mathrm{weak}}$ & $T{=}1$, $c{=}\frac14$ & $h$ & $a$ & $\rho_{\mathrm{strong}}$ & $T{=}32$, $c{=}1$ \\
\midrule
Random-field Ising VQE & 1.198 & 1.219 & 0.942 & 1.042 & 0.982 & 0.979 \\
XXZ chain VQE & 1.000 & 1.025 & 0.965 & 1.098 & 1.060 & 1.058 \\
Weighted MaxCut VQE & 1.000 & 1.003 & 1.000 & 1.003 & 1.003 & 1.003 \\
Random angles & 1.330 & 1.282 & 0.972 & 1.091 & 1.061 & 1.060 \\
\bottomrule
\end{tabular}

\end{table}

\subsection{Realizable configurations}
\label{sec:num-realizable}

We impose the grid structure of the positions as the position graph: positions on the same qubit in consecutive layers and on neighboring qubits in the same layer are adjacent, a stand-in for the graph of a measurement pattern, and traps of one round must form an independent set. We compare two families: the two color classes of the checkerboard 2-coloring, and all independent sets, whose achievable marginals are given by \cref{lem:gwf}. With $T=2$ rounds and $c=\frac12$, \cref{tab:realizable} shows that the comparison between the server models persists. Against a leak-limited server the class-average placement is again better than full tailoring, by \NrzIsFull\% (Ising) and \NrzRaFull\% (random angles) with independent sets, and partitions improve on it by at most \NrzBestMax\% across classes, families and $T\in\{1,2,4\}$. The informed gain of tailoring itself shrinks to \NrzIsInfGain\% (Ising) and \NrzRaInfGain\% (random angles), because the independence constraints prevent concentrating traps. For the XXZ and MaxCut classes every instance has two adjacent positions with damage above 0.999, so no placement on independent sets does better than $(1-c/2)^T$ and all rules cost the same.

\begin{table}[!htbp]
\centering
\caption{Realizable configurations on the position grid ($T=2$ rounds, $c=1/2$): informed and leak-limited costs of the best leak-free placement and of full tailoring, the best partition and the optimized hidden rule.}
\label{tab:realizable}
\small
\begin{tabular}{@{}llcccccc@{}}
\toprule
& & \multicolumn{2}{c}{Informed} & \multicolumn{4}{c}{Leak-limited} \\
\cmidrule(lr){3-4}\cmidrule(l){5-8}
Class & Family & free & full & free & full & best & hidden \\
\midrule
Ising & 2-coloring & 0.516 & 0.511 & 0.422 & 0.511 & 0.422 & 0.422 \\
 & indep.\ sets & 0.516 & 0.511 & 0.422 & 0.511 & 0.422 & 0.415 \\
Random angles & 2-coloring & 0.409 & 0.395 & 0.305 & 0.395 & 0.305 & 0.302 \\
 & indep.\ sets & 0.409 & 0.388 & 0.299 & 0.388 & 0.299 & 0.292 \\
\bottomrule
\end{tabular}

\end{table}

\subsection{Estimated profiles, privacy and several positions}
\label{sec:num-other}

\begin{figure}[!htbp]
\centering
\includegraphics[width=0.76\textwidth]{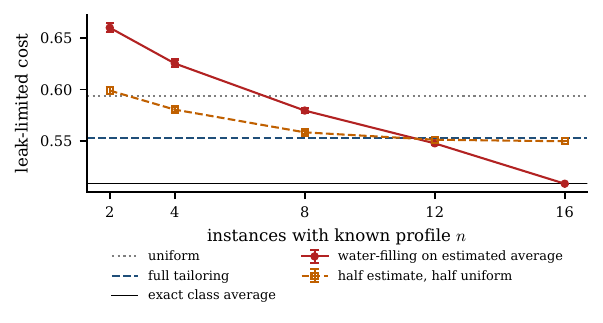}
\caption{Leak-limited cost of water-filling on the profile estimated from $n$ random Ising instances (400 draws per $n$, 95\% intervals) and of its half-and-half mixture with uniform placement.}
\label{fig:estimate}
\end{figure}

The class-average placement needs the class profile. \Cref{fig:estimate} shows the leak-limited cost when the client water-fills on the profile estimated from $n$ random instances while the server knows the true class: $\NestEight$ at $n=8$ and $\NestTwelve$ at $n=12$, where the estimate beats full tailoring in \NestTwelveFrac\% of draws. Mixing with uniform placement helps for small $n$ ($\NestMixFour$ at $n=4$).

\begin{figure}[!htbp]
\centering
\includegraphics[width=0.76\textwidth]{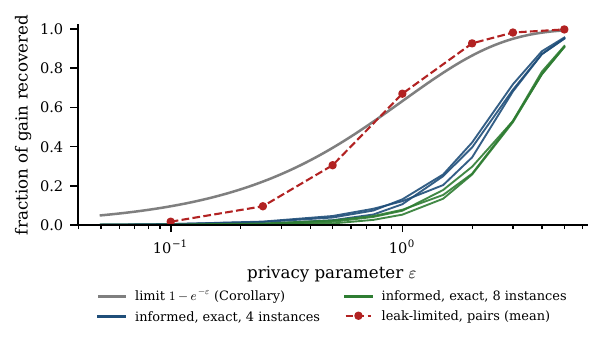}
\caption{Fraction of the gain recovered by $\varepsilon$-label private rules: informed model, exact optimum for three sub-classes each of four and eight Ising instances; the limit $1-e^{-\varepsilon}$; leak-limited model, pairs with a value of information above $10^{-3}$.}
\label{fig:privacy}
\end{figure}

Under label privacy (\cref{fig:privacy}), the exact informed optimum of \cref{alg:priv} recovers \NprivOneMin\% to \NprivOneMax\% of the informed gain at $\varepsilon=1$ for six sub-classes, far below the limit $1-e^{-1}=63\%$ of \cref{cor:simple}; against a leak-limited server, an $\varepsilon=1$ private rule improves on the leak-free optimum of a pair by \NprivLimOne\% on average.

\begin{figure}[!htbp]
\centering
\includegraphics[width=\textwidth]{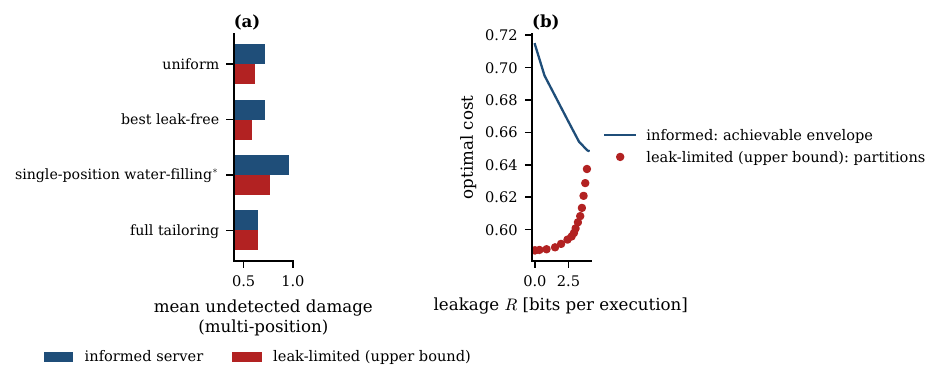}
\caption{Deviations on several positions, Ising class. (a) Mean multi-position undetected damage of four placements; leak-limited values use the conservative cost of \cref{eq:grob}. $^{*}$Per-instance water-filling for the informed server, class-average water-filling for the leak-limited server. (b) Achievable optimal costs against leakage.}
\label{fig:robust}
\end{figure}

For deviations on several positions (\cref{fig:robust}), single-position water-filling is worse than uniform placement against an informed server ($\NrobWF$ against $\NrobUnif$), in line with Ref.~\cite[Prop.~2]{mohamed2026where}, and robust tailoring reduces the informed cost to $\NrobTail$. With the conservative leak-limited cost of \cref{eq:grob}, the robust class-average placement costs $\NLrobFree$ and full tailoring $\NLrobFull$, \NLrobRelFull\% more, and greedy merging found no partition below the leak-free optimum.

\subsection{Repeated use and probing}
\label{sec:num-repeated}

\Cref{tab:compose} shows the leakage of randomized rules from \cref{alg:ba} when a fresh label is drawn in each of $k$ sessions: a rule leaking \NcompRone{} bits per session leaks \NcompRfour{} bits after four, whereas a cached label stays at \NcompRone{} bits. For iterative delegation within a fixed budget, we recorded per-iteration damage profiles of the Ising class under noisy gradient descent \cite{mitarai2018quantum,schuld2019evaluating}. With per-iteration water-filling placements, the hypotheses of \cref{thm:session}(3) hold in every recorded session: the smallest $\ell_1$ distance between a real-iteration placement and the dummy placement is $\NminLdummy$, and between consecutive real placements $\NminLconsec$, so the server recovers $\tau$ exactly. Coarse per-iteration labels with three or four classes separate instances 0 and 5 completely from iteration \NcoarseThreeFirst{} and \NcoarseFourFirst{}, respectively.

\begin{table}[!htbp]
\centering
\caption{Leakage $I(C;L_1,\dots,L_k)$ in bits after $k$ sessions with fresh labels, for four randomized rules (identified by their informed cost). A cached label keeps the $k=1$ value.}
\label{tab:compose}
\small
\begin{tabular}{@{}ccccc@{}}
\toprule
Cost & $k=1$ & $k=2$ & $k=3$ & $k=4$ \\
\midrule
0.678 & 0.40 & 0.71 & 0.95 & 1.15 \\
0.631 & 1.31 & 1.93 & 2.29 & 2.53 \\
0.590 & 2.44 & 3.07 & 3.34 & 3.48 \\
0.563 & 3.43 & 3.84 & 3.94 & 3.97 \\
\bottomrule
\end{tabular}

\end{table}

\begin{figure}[!htbp]
\centering
\includegraphics[width=\textwidth]{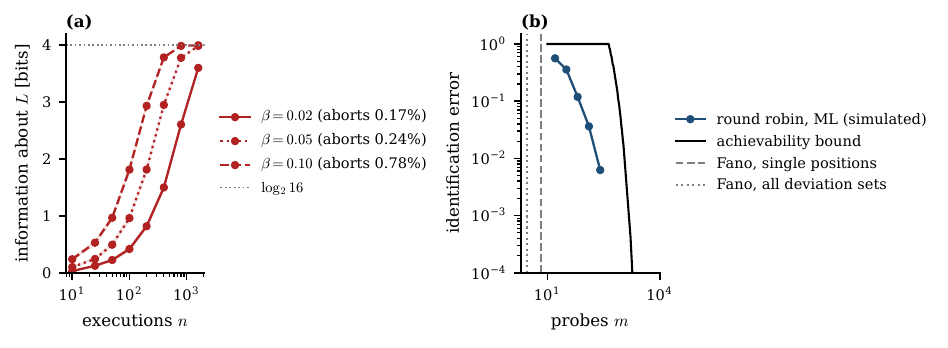}
\caption{Learning the optimized hidden label. (a) Information gained by the adaptive server of \cref{alg:probe} for three probing rates (95\% bands over 640 runs). (b) Identification error of round-robin probing with maximum-likelihood decoding (800 trials per point), the bound of \cref{thm:probe}, and the converses of \cref{prop:fano} for single positions and for all sets.}
\label{fig:probing}
\end{figure}

\Cref{fig:probing,tab:probe} concern the optimized hidden rule of the Ising class ($K=16$). Probing sets of positions is more informative than single positions: the largest capacity rises from $\NcapZero$ to $\NLsetsCap$ bits, attained by a set of $\NLsetsSize$ positions, and the converse falls from $\NfanoZero$ to $\NLsetsFano$ probes. Round-robin probing on single positions reaches an error of $\NrrErrTwoFiftySix$ after 256 probes and none in 800 trials after 512. The adaptive server of \cref{alg:probe} probing 5\% of executions gains \NadFourHundred{} of the four bits within 400 executions and \NadEightHundred{} (standard error \NadSeEight) within 800, at an abort rate of \NabortFive\%. Once the label is learned, the hidden rule costs at least $\Dfull=\NLFull$ against $\NLHidden$ while hidden.

\begin{table}[!htbp]
\centering
\caption{Probing constants for the optimized hidden rule ($K=16$, $\delta=0.05$, $\beta=0.05$).}
\label{tab:probe}
\small
\begin{tabular}{@{}lcccc@{}}
\toprule
& \multicolumn{2}{c}{Single positions} & \multicolumn{2}{c}{All deviation sets} \\
\cmidrule(lr){2-3}\cmidrule(l){4-5}
& $\eta=0$ & $\eta=0.02$ & $\eta=0$ & $\eta=0.02$ \\
\midrule
$\Chmin$ [nats] & 0.0962 & 0.0359 & 0.0962 & 0.0473 \\
Probe deviations used & 15 & 14 & 77 & 80 \\
Executions, \cref{cor:probe} & 18{,}094 & 44{,}711 & 92{,}882 & 194{,}733 \\
Capacity Cap [bits] & 0.411 & 0.354 & 0.958 & 0.888 \\
Probes needed, \cref{prop:fano} & $\ge7$ & $\ge8$ & $\ge3$ & $\ge4$ \\
\bottomrule
\end{tabular}

\end{table}

\section{Implications and limitations}
\label{sec:discussion}

The placement game of Ref.~\cite{mohamed2026where} evaluates each computation against the best attack on it, the informed model. Under it, tailoring traps to the computation is a large improvement bought with a leak. On average over the computations a client runs, a blind server is limited to the leak, tailoring also improves its aim, and in all four classes the class-average placement was better than full tailoring at $T=8$ and $c=\frac12$; only under strong detection did full tailoring overtake it, for the Ising class. The informed cost remains the right guarantee for every individual computation, and under it leak-free placements are weak, so the two models answer different questions and should be reported together.

\Cref{sec:when} gives the conditions behind this picture. Tailoring cannot help when the damage of the class-optimal Pauli types is proportional across computations on the active set (\cref{cor:proportional}), hardly helps under weak detection (\cref{thm:limits}(1)), and, for independent traps with a common active set, in particular under strong detection, full tailoring helps only if the heterogeneity of the profiles outweighs the Pauli ambiguity that a leak-free placement leaves the server (\cref{thm:limits}(2)). For protocol design this suggests first optimizing placements with class-level information, declaring any further computation-dependent placement as part of the leak, caching randomized labels, keeping session-fixed labels with public schedules in iterative workloads within the fixed budget of Ref.~\cite{mohamed2026stopping}, and not relying on hidden labels beyond the number of executions that \cref{thm:probe,prop:fano} allow.

The analysis has limitations. Blindness for label-indexed placements follows from Ref.~\cite{kapourniotis2022unifying} when each placement is implemented as a trappified scheme. The server is assumed persistent, as in Ref.~\cite{mohamed2026where}. A server that deviates in each round with a tuned probability is not covered: in the Ising class at $T=32$ and $c=1$, such a server raises the cost of full tailoring from $\NnpFullP$ to $\NnpFullN$ and that of the class-average placement from $\NnpFreeP$ to $\NnpFreeN$, which reverses their order, while at $T=8$ and $c=\frac12$ neither cost changes. For general servers, Ref.~\cite[Thm.~5]{mohamed2026where} gives an $O(1/T)$ guarantee, and the leakage analysis of that regime is open. The realizable experiment uses the grid of circuit positions as a stand-in for a measurement-pattern graph and covers single-position deviations; correlated detection enters only through $f$. The damage measure covers observables diagonal in the measured basis, the profiles are computed exactly, which a client of a hard computation cannot do, and the class-average placement is sensitive to estimation error (\cref{fig:estimate}). The leak-limited cost assumes that the server's prior is the client's prior. The multi-position leak-limited cost is a conservative bound, the exact optimum is available only for classes of two and three computations, and probing assumes that the client keeps delegating after aborts.

\section{Conclusion}
\label{sec:conclusion}

Tailoring trap placement to a damage profile that depends on the measurement angles, a refinement of the public profiles of Ref.~\cite{mohamed2026where}, makes the placement a function of the client's secret. Under blindness the server learns at most the placement label, and its best response to its posterior over the computation, choosing both the position and the Pauli type, determines the client's average cost through a function $G$ of the posterior. Information helps only where $G$ is not convex; it is worth little when the damage of the class-optimal Pauli types is nearly proportional across computations or detection is weak, and for independent traps under strong detection the heterogeneity of the profiles competes with the Pauli ambiguity that a leak-free placement leaves the server. The value-of-information results and the certificate hold for realizable trap configurations as well, where even the informed gain of tailoring is small. In four classes of delegated circuits with $T=8$ and $c=\frac12$, water-filling on the class-average profile was better than full tailoring and within \NclsVoIMax\% of every announced rule. Trap placement should therefore first be optimized with class-level information, and any further use of the client's secret should be evaluated against a server limited to the leak and declared as part of it.

\backmatter

\section*{Statements and Declarations}

\begin{itemize}
\item \textbf{Competing interests:} The authors declare no competing interests.
\item \textbf{Funding:} This work did not receive any funding.
\item \textbf{Data availability:} The data that support the findings of this article will be available directly from the authors upon request.

\end{itemize}

\bibliography{references}

\end{document}